\documentclass[prc,superscriptaddress]{revtex4-2}
\usepackage{graphicx}
\usepackage{natbib}
\usepackage{xcolor}

\usepackage{subfig}
\usepackage{float}
\usepackage{amsmath,amssymb,bm,bbm}
\usepackage{hyperref}
\usepackage{changes} 
\usepackage{appendix}

\usepackage{amsthm}
\usepackage{mathrsfs}
\usepackage{todonotes}

\usepackage{multirow}
\newcommand{\ket}[1]{ | #1 \rangle }
\newcommand{\overlap}[2]{\langle #1 | #2 \rangle}
\newcommand{\elmx}[3]{\langle #1 | #2 | #3 \rangle}

\begin{document}

\newtheorem*{theorem}{Theorem} 

\title{Recent developments
 in shell-model methods for nuclear structure
}

\author{Calvin W. Johnson}
\affiliation{ San Diego State University,
5500 Campanile Drive, San Diego, CA 92182}

\author{Duy-Duc Dao}
\affiliation{ Universit\'e de Strasbourg, CNRS, IPHC UMR7178, 23 rue du Loess, F-67000 Strasbourg, France}

\author{Noritaka Shimizu}
\affiliation{Center for Computational Sciences, University of Tsukuba, Tsukuba, Ibaraki 305-8577, Japan, and
Center for Nuclear Study, The University of Tokyo, Hongo, Tokyo 113-0033, Japan}

\author{Fr\'ed\'eric Nowacki}
\affiliation{ Universit\'e de Strasbourg, CNRS, IPHC UMR7178, 23 rue du Loess, F-67000 Strasbourg, France}

\begin{abstract}
The interacting nuclear shell model, an example of the configuration-interaction method where one expands wave functions in a basis, is a flexible and intuitive approach to nuclear structure, and continues to be used even after more than seventy years.  Much of the history of the shell-model can be
 understood through the story of constructing the basis.
 Simple basis states, such as Slater determinants with fixed total $J_z$ or $M$, 
 are easy and efficient to work with, but require 
 large dimensions to build up 
 collectivity and other correlations.
More complicated basis states may 
capture much of the physics, but 
also 
come with significant computational overhead. 
The exponential growth 
of the dimensions of `simple' bases, 
limiting current calculations even on 
modern supercomputers, 
has spurred interest in bases that both 
capture collectivity, in particular deformation and pairing correlations, but 
are nonetheless practical.
 We explore three recent developments: the Monte Carlo Shell Model built upon quasi-particle vacua; the discrete non-orthogonal basis shell model; and the
 weak proton-neutron entanglement approximation. Each of these capture important collective modes in the nucleus, and will help to keep the shell model a forefront tool into the near future.
\end{abstract}

\maketitle

\section{Introduction}

At the birth of modern quantum mechanics a century ago, Schr\"odinger calculated the 
energy levels of a neutral hydrogen atom using his eponymous differential equation. 
Soon afterwards came extensions to many-electron systems~\cite{shavitt1998history}, introducing 
tools still in use today, such as Hartree's  mean-field approximation~\cite{hartree1928wave}, and expansion in a basis:
\begin{equation}
| \Psi \rangle = \sum_r c_r | \phi_r \rangle.    \label{eq:basis_expansion}
\end{equation}
Particularly convenient  for many-body systems is an expansion in the basis states built from the products of 
single-particle states~\cite{slater1929theory} leading to more or less the modern conception of configuration-interaction~\cite{condon1930theory}. 

The analogous developments for nuclei took longer, in large part because, 
despite early (c.~1935-7) discussions of nucleon ``shells'' ~\cite{RevModPhys.8.82,feenberg1937structure}, 
evidence for shell closures (nicknamed, somewhat sardonically, ``magic numbers'' by Wigner) did not crystallize until 1948~\cite{PhysRev.74.235}.  Shortly afterwards 
Mayer~\cite{PhysRev.75.1969,PhysRev.78.16} and Haxel, Jensen and Suess~\cite{PhysRev.75.1766.2} used spin-orbit splitting to explain them.
Once the analogy with atomic shell structure became clear, configuration-interaction (CI) approaches to nuclear structure could take off; we consider  highlights of the 
history in Section \ref{sec:history}.

As we will emphasize throughout this paper, for the basis  one can choose states which are ``simple'' and easy to construct (and easy to compute matrix elements for), but at the price of requiring many such basis states to build up important correlations; or, instead, one can choose fewer
``complicated'' basis states which incorporate important correlations, but which correspondingly are more complicated to construct and extract matrix elements from. 
We will revisit this dichotomy in Section \ref{sec:simple.v.collective}. 
For now we 
observe that this dichotomy can be partially though not entirely discussed in terms of quantum numbers. ``Quantum numbers,'' of course, typically refer to classically conserved (exactly or approximately) properties, and are usually associated with eigenvalues from group operators, 
such as the total angular momentum $J$ or the $z$-component of angular momentum, $J_z$ or $M$.
(Other quantum numbers may not be exactly conserved--such as total orbital angular 
momentum $L$ or total intrinsic spin $S$--but nonetheless can be useful in discussing the structure of wave functions.) 
 Quantum numbers for exact symmetries have a role to play regarding the basis: eigenstates of the nuclear Hamiltonian must also be eigenstates of total $\hat{J}^2$ and thus have `good' 
 total $J$, as well as good total $z$-component or $M$ and parity.

 It is very easy to construct basis states with good $M$, as discussed below. 
 Such a basis is said to be 
 in the $M$-scheme;
 because $M$ is a good quantum number, 
 the nuclear Hamiltonian is naturally block-diagonal in $M$ and one only need to 
 compute basis states with a single, fixed value of $M$.
 One can also have a $J$-scheme basis, that is a basis of states with a fixed 
 value of $J$. One can also have a $JT$-scheme basis, where isospin $T$ is also a good quantum number. Such states are either constructed as a linear combination of 
 $M$-scheme states, or through a projection via quadrature~\cite{RingSchuck1980} or linear algebra~\cite{PhysRevC.96.064304}  from some other state. $J$-scheme bases have smaller dimensions than $M$-scheme bases, 
 but are more complicated to construct and to calculate their matrix elements.

Going beyond angular momentum is quadrupole deformation and collectivity, already present in the liquid drop model and its offshoot, the Bohr-Mottelson model. 
By adding the quadrupole operators $Q_{2 \mu}$ to the generators of orbital angular momentum, $\vec{L}$, 
 one arrives at the group SU(3). It was the 
triumph of Elliott~\cite{elliott1958collective,harvey1968nuclear} to construct an exact representation in terms of fermion creation and annihilation operators--that is, in the shell model, thus incorporating 
the liquid drop into the shell model.

Neither Elliott's SU(3) nor its symplectic extension Sp(3,R)~\cite{dytrych2008ab,mccoy2026symplectic} are exact symmetries 
of realistic nuclear Hamiltonians, but they are not too far off, so that one finds 
that  many nuclear wave functions are dominated by states in just a few irreps (that is, 
subspaces defined by the Casimirs of the group), which is a fraction of the 
full Hilbert space. The connection between SU(3) and deformation means that one can, 
to a good approximation, map SU(3) irreps to the Bohr deformation parameters $\beta$, $\gamma$~\cite{castanos1988:su3-shape}. Thus, an SU(3) or other ``symmetry-adapted'' (SA) basis is much smaller and carries significant physics more insight than the $J$-scheme and $M$-scheme bases. 
The problem is that no one group-theoretical scheme encompasses all collective behaviors of nuclei: SU(3)/Sp(3,R) capture deformation, while SU(4) captures spin-isospin collectivity~\cite{PhysRevC.47.623}, and seniority (pairing) is idealized 
in a quasi-spin framework, using an SU(2) distinct from angular momentum~\cite{Iachello-10.1007/3-540-11572-2_1,Arima-10.1007/3-540-11572-2_2,talmi1993simple}.

But, as even non-experts might imagine, such group-theoretic states are in general complicated to construct and complicated to extract matrix elements from~\cite{mccoy2026symplectic}. Furthermore, other important nuclear phenomena, such as spin-orbit splitting and pairing, can mix SU(3) and SU(4) irreps~\cite{PhysRevC.47.623,PhysRevC.66.034312}.
The trade-off between simplicity and collectivity is at the heart of this paper, with deformation and pairing making competing demands on basis selection. We will foreground these issues throughout.

In the next section we review relevant pieces of the history of nuclear structure calculations, with a focus on developments relevant to our themes, especially the development of 
highly efficient codes using simple $M$-scheme bases.  
Yet such codes struggle with exponentially growing basis dimensions, 
as summarized by the back-and-forth between simplicity and collectivity discussed in Section \ref{sec:simple.v.collective}.
Thus, 
we cover three developments in building in 
collective behavior in configuration-interaction calculations: 
the Monte Carlo shell model, in particular the recent development of 
using quasi-particle vacua in Section \ref{sec:MCSM}; 
the discrete non-orthogonal shell model in Section \ref{sec:DNO}; 
and finally, in Section \ref{sec:wea} we give an overview of the novel weak proton-neutron entanglement approximation.

\section{    A
     brief history of nuclear configuration-interaction}

\label{sec:history}

Much of this story is told elsewhere \cite{RevModPhys.77.427,barrett2013ab}. We recapitulate the 
points relevant to our themes.

\subsection{
 1950s - 60s: Small beginnings, small matrices}

Early applications of the nuclear shell model relied upon an extreme single-particle picture~\cite{PhysRev.77.771,PhysRev.78.16},
but by the mid-1950s mixing of different configurations had been  introduced~\cite{PhysRev.101.216,PhysRev.105.1563}. A major challenge in these 
calculations were computing matrix elements between many-body basis states. In most cases, such matrix elements 
were computed, explicitly or implicitly, using coefficients of fractional parentage~\cite{jahn1951theoretical,edmonds1952studies,deveikis2002calculation}. Coefficients of fraction parentage (CFPs) 
decompose a state of $A$ fermions with good angular momentum $J$ (and often isospin) into the 
sum of tensor products of one- or two-fermion states coupled to $A-1$- or $A-2$-fermion states, 
respectively, allowing one to compute matrix elements of one- or two-body operators.  These 
early calculations were limited in the number of configurations considered, in part because 
of the complications in computing CFPs~\cite{Moshinsky1969}, as well as the limited 
computing power available to solve matrix eigenvalue problems. Nonetheless, this approach led to 
the first general nuclear configuration-interaction code, the Oak Ridge-Rochester code~\cite{french1969complex}, written 
primarily by Edith Halbert and J. Bruce French, handling dimensions on the order of $10^1$-$10^2$. It was also during this time that Cohen and Kurath developed shell-model interaction matrix elements suitable for valence nucleons throughout the $0p$-shell~\cite{cohen1965effective}.

\subsection{
 1970s and 1980s: The Lanczos breakthrough}

 Driven largely by the space race, computing power in the 1970s began to accelerate. Even so, solving large matrix eigenvalue problems remained a problem. Generating CFPs to use in computing matrix elements is time-consuming.  
Furthermore, the standard algorithm for finding all eigenpairs of a matrix eigenvalue problem,
 \begin{equation}
 \hat{H} | \Psi_r \rangle = E_r | \Psi_r\rangle,    \label{eigenpairs}
 \end{equation}
 the Householder algorithm~\cite{wilkinson1965algebraic}, scales like (basis dimension)$^3$. Worse, 
 most of the eigenpairs found via Householder are not useful, as only the low-lying nuclear states are individually accessible by experiment. If the basis dimension of the space is 1000, and only five states are known experimentally or are of interest, 
 then 995 of the generated eigenpairs are, in a sense, `wasted information.' 

 In the early 1970s, however, the Glasgow group~\cite{whitehead1972numerical,whitehead1977computational},  deftly introduced two innovations. It is an example of how thinking differently, and in particular thinking like a computer, can lead to radical advances. 

\textit{The Lanczos algorithm.} The first innovation by the Glasgow group was the adoption of the Lanczos algorithm~\cite{lanczos1950iteration,cullum2002lanczos}, where one finds approximate 
solutions in a small subspace. The Krylov subspace used by the Lanczos algorithm 
is spanned by the orthonormal Lanczos basis vectors, $\{ |v_n \rangle \}$, which are generated iteratively,
starting from an initial vector, $| v_1 \rangle$, sometimes called the pivot:
\begin{eqnarray}
 \hat{H} | v_1 \rangle & = &  \,\,\,\,\,\, \,\,\,\,\,\,\,\,\,\,\,\, \,\,\,\,  \alpha_1 | v_1 \rangle + \beta_1 | v_{2} \rangle, \nonumber \\
        \hat{H} | v_2 \rangle & = & \beta_{1} | v_{1} \rangle  +  \alpha_2 | v_2 \rangle + \beta_2 | v_{3} \rangle, \nonumber\\
        & \ldots &  \nonumber \\
        \hat{H} | v_n \rangle & = &\beta_{n-1} | v_{n-1} \rangle  +  \alpha_n | v_n \rangle + \beta_n | v_{n+1} \rangle \label{lanczos} \\
                & \ldots &  \nonumber 
\end{eqnarray}
At each iteration, one creates a new Lanczos basis vector. In the Lanczos basis, the 
Hamiltonian is now by construction tridiagonal, which can be efficiently solved for its eigenpairs \cite{golub1977block}. 

The downside of the Lanczos algorithm is that while Eq.~(\ref{lanczos}) is formally correct in exact 
arithmetic, at finite numerical precision, round-off error at each iteration leads to reintroducing tiny components 
of previous Lanczos vectors. 
These small components must be removed through explicit orthogonalization, or else they will grow in 
magnitude and give rise to ``ghost eigenvectors''~\cite{golub1977block,parlett1979lanczos}. The burden of enforced orthogonality grows 
with the number of iterations. It turns out that, for the complete transformation of a matrix to tridiagonal form, 
Householder is more efficient than Lanczos. 

But, one does not need to completely transform the Hamiltonian. If one halts at $K$ iterations, 
so that one has a $K$-dimensioned subspace, the resulting tridiagonal matrix is a $K \times K$ 
approximation to the full Hamiltonian,
\begin{equation}
    \hat{H}^{(K)} = \left ( \begin{array}{cccccccc} 
    \alpha_1 & \beta_1 &  0 & 0  &  &  0 & 0 & 0 \\
    \beta_1 & \alpha_2  & \beta_2  & 0 & & 0 & 0 & 0 \\
    0 & \beta_2 & \alpha_3  & \beta_3 & \ldots & 0 & 0 & 0 \\
& & \vdots &   & \ddots & & & \\
 0 & 0 & 0 & &  &  \beta_{K-2} & \alpha_{K-1}  & \beta_{K-1} \\
 0 & 0 & 0 & & &  0 &   \beta_{K-1} & \alpha_{K}
    \end{array}
    \right )
\end{equation}
(Note that we need $K$ iterations to generate $\alpha_K$; although this also generates the vector $ |v_{K+1} \rangle$ and the matrix element $\beta_K$, one  needs an additional iteration to 
compute the diagonal element $\alpha_{K+1}$.) 

One can find the eigenpairs of this  truncated
matrix, 
\begin{equation}
    \hat{H}^{(K)} | \tilde{\psi}_r^{(K)} \rangle = E^{(K)}_{r} | \tilde{\psi}_r^{(K)} \rangle. \label{truncated_eigenpairs}
\end{equation}
By the variational principle, the  ground state energy of this truncated matrix bounds by above the true ground state energy:
$E^{(K)}_{{1}} \geq E_1$, and   as $K$ increases, 
$ E^{(K)}_{{1}} \rightarrow E_1$, the full space ground state energy.
The same is true for all low-lying energies, and as the model space increases, 
one should regain the eigenstates.

What is not immediately obvious is that in general the extremal eigenpairs, including the low-lying eigenpairs, converge quickest. 
Often one can obtain the ground state in around fifty iterations or less, and even five levels can be converged with around one hundred and fifty iterations. 
This can be understood in terms of the classical moments problem~\cite{whitehead1980moment}.
There are many extensions to Lanczos, 
such as thick-restart Lanczos~\cite{wu2000thick}, and 
block Lanczos~\cite{golub1977block,shimizu2019thick,zbikowski2023bootstrapped}, as well as other related 
reduced basis methods~\cite{knyazev2001toward}.

By providing an efficient algorithm for extracting a few low-lying eigenpairs even in extremely large basis dimensions, the Lanczos algorithm helped to establish a new frontier in nuclear structure calculations.

\textit{$M$-scheme bases.}
In additional to  the Lanczos algorithm, the Glasgow group introduced another key innovation: 
 the bit representation of 
 so-called $M$-scheme states. The Oak Ridge-Rochester and other codes used  a $J$-scheme basis.  The $M$-scheme basis used by the Glasgow group and many others since might at first  seem to be counterproductive. Calculations for fixed $M$  have  greater dimensions than for fixed $J$, as any basis with a given $M$ contains all the $J$-bases with $J \geq |M|$. 

 But, working in the bit representation, it is both much easier to generate an $M$-scheme basis and much easier to compute matrix elements in that 
 basis.  Consider single-particle states labeled by $i$, each with 
 angular momentum $j_i$ and $z$-component $m_i$ (and any other relevant quantum numbers). 
 In second quantization, we can construct a state with fermion creation operators $\hat{a}^\dagger_i$, i.e.
 \begin{equation}
     \hat{a}^\dagger_1  \hat{a}^\dagger_2  \hat{a}^\dagger_3 \ldots | 0 \rangle,  
 \end{equation}
 where $| 0 \rangle$ is the fermion vacuum state. This is the occupation  or second quantized representation of a Slater determinant; although technically not a determinant, 
 we will for simplicity refer to such states, as well as their bit representations, as Slater determinants.
Since a 
 fermion single particle state can only be empty or occupied, one can efficiently represent this with bits: a 
 `0' denotes an unoccupied state and a `1'  an occupied state. 
 Thus, to uniquely and unambiguously represent any such state, we only need to list the occupied single-particle states as a simple bit string, for example, 01101001.  

 If  each single particle state $i$ is an eigenstate of $J_z$ and thus has a good value $m_i$, then under angular momentum addition rules, 
 for a given Slater determinant the total $M= \sum_i m_i$, where  the sum is over the
 occupied states, easing the efficient construction of an $M$-scheme basis. 
 
 Also easy  in the $M$-scheme is the computation of 
 matrix elements. Although the nuclear Hamiltonian is rotationally invariant, one can uncouple 
 any two-body operators (and also one- and three-body operators, of any angular momentum rank), to 
 write~\cite{bg77},
 \begin{equation}
     \hat{H} = \frac{1}{4} \sum_{ijkl} V_{ijkl} \hat{a}^\dagger_i \hat{a}^\dagger_j
     \hat{a}_l \hat{a}_k.  \label{twobody_uncoupled}
 \end{equation}
Applying the operator in Eq.~(\ref{twobody_uncoupled}) to the bit representation of an $M$-scheme 
basis is straightforward.
 The annihilation operator $\hat{a}_i$ changes a `1' bit for the $i$th state to a `0', 
 while the creation operator $\hat{a}^\dagger_i$ does the reverse. Such manipulations can be done 
 efficiently with bit-operation routines found in high level languages such as Fortran. One has to keep 
 track of antisymmetry via phases, but in practice this boils down to counting the number of occupied bits an operator must move (and anticommute) past.

 Conversely, computing matrix elements in a $J$-scheme basis, or using some other symmetry, 
 is significantly much more complicated. One must either use CFPs or some recursive equivalent, see for example Ref.~\cite{mccoy2026symplectic}, or expand the coupled basis states in the easily computed 
 $M$-scheme~\cite{dytrych2008ab}. This was the strategy of the $JT$-scheme {\sc OXBASH} shell model code~\cite{rae1983oxford}, which was widely used in the late decades of the twentieth century. {\sc OXBASH} was later succeeded by the 
 {\sc NuShell} and {\sc NuShellX} codes~\cite{brown2014shell}, which also represented $J$-scheme basis in the $M$-scheme. 
 The $J$-scheme coupled code NATHAN~\cite{PhysRevC.59.2033} builds the matrix elements with the usual technique of the Oak-Ridge/Rochester group in a seniority basis taking benefit of the SU(2) quasi-spin formalism~\cite{Iachello-10.1007/3-540-11572-2_1,Arima-10.1007/3-540-11572-2_2} to reduce the storage CFPs through a Wigner-Eckart reduction, the dependency with particle number being incorporated in a Clebsch-Gordan coefficient~\cite{RevModPhys.77.427}. 
Furthermore, an $M$-scheme basis, despite having larger dimensions than 
a $J$-scheme basis for the same problem, leads to a very sparse Hamiltonian matrix. 
For any given term 
in Eq.~(\ref{twobody_uncoupled}), the matrix element between two basis Slater 
determinants looks like, for example,
\begin{equation}
    \langle \phi_1 | \hat{a}^\dagger_{17} \hat{a}^\dagger_{23} \hat{a}_8 \hat{a}_3
    | \phi_2 \rangle. \label{example_me}
\end{equation}
In the expression Eq.~(\ref{example_me}), the operators will changes bits in 
locations 3 and 8 from 1 (occupied) to 0 (unoccupied), and bits in 
locations 17 and 23 from 0 (unoccupied) to 1 (occupied). Therefore, 
the matrix element in expression Eq.~(\ref{example_me}) can only be nonzero 
if the Slater determinant $ | \phi_2 \rangle$ has bits 3 and 8 occupied, 
and if $ | \phi_1 \rangle$ has bits 17 and 23 unoccupied. Furthermore, all the other 
bits, which are spectators, must be identical. If one is restricted 
to at most two-body operators, any two Slater determinants that differ by 
three or more bits must have matrix elements that are zero, leading to 
a very sparse representation of the Hamiltonian. (The Lanczos algorithm is often 
mentioned in relation to sparse matrices, e.g., \cite{koslowski1993linear},
but use of the Lanczos algorithm is not limited to sparse matrices.)

Because 
$J$-scheme basis states are either explicitly or implicitly superpositions of $M$-scheme basis states, the matrix element between two $J$-scheme basis states is 
sum of expressions such as Eq.~(\ref{example_me}) and there is a higher probability 
of at least one nonzero term contributing. This leads to matrices in a $J$-scheme 
basis being much less sparse.

 This  points to a major theme of this paper: there are always trade-offs, in particular, between simplicity of calculations, and `physics.' Nuclear states have good angular momentum $J$, leading to the Hamiltonian being block-diagonal in $J$; but computing matrix elements in a $J$-scheme basis is significantly more time-consuming, and even more so when using other symmetries, so that in such frameworks the dominant part of the computing time budget is in computing the Hamiltonian matrix elements. $M$-scheme 
 calculations have larger dimensions, but generating the matrix elements takes significantly less time.
In Section~\ref{sec:simple.v.collective}, we  discuss additional advantages.

 In the 1980s, these development powered many shell-model calculations, with the development of interactions suitable for the $1s$-$0d$ valence space, such as 
 USDA and USDB~\cite{PhysRevC.74.034315}.

\subsection{
 1990s: Monte Carlo and on-the-fly algorithms}

Despite the innovations of bit-string representations of $M$-scheme bases and the Lanczos 
algorithm for extracting low-lying eigenpairs, the explosive exponential growth of 
the basis dimension with either single-particle states or number of particles means one can easily  
find cases well beyond the reach of even the most powerful supercomputer.  This has driven the 
continual search for 
alternative many-body methods. 

\textit{Monte Carlo path integrals.}
If one starts from a trial wave function $| \Psi_T \rangle$ that has at least some 
overlap with the ground state, then one can apply the imaginary-time 
evolution operator $e^ {- \beta \hat{H}} $ to recover the ground state:
\begin{equation}
 \lim_{\beta \rightarrow \infty } e^ {- \beta \hat{H}}  | \Psi_T \rangle \rightarrow   | \mathrm{g.s.} \rangle, \label{Boltzmann}
\end{equation}
up to some normalization. This is the basis of diffusion or Green's function quantum Monte Carlo~\cite{lynn2019quantum}, 
which produced some of the first \textit{ab initio} calculations for light nuclei~\cite{PhysRevC.36.2026}. 

Eq.~(\ref{Boltzmann}) is challenging to implement because exponentiating a two-body operator is 
nontrivial. Exponentiating a one-body operator, $\hat{\rho}$, however, is straightforward. 
By Thouless' theorem~\cite{thouless1961vibrational,RingSchuck1980}, the exponential of a one-body operator applied to a Slater determinant,  $| \Psi\rangle$, is another Slater determinant,
\begin{equation}
    e^{ \hat{\rho}} | \Psi \rangle = | \Psi^\prime \rangle.
\label{eq:Thouless1}
\end{equation}

 Eq.~(\ref{eq:Thouless1}) is straightforward to implement for Slater determinants.
While the $M$-scheme bit-representation of Slater determinants discussed in the previous section, with its \textit{fixed} single-particle states, allows for fast, efficient calculations of many matrix elements, we must instead turn to a more general representation 
of Slater determinants.  One can always perform a  unitary transformation on the fermion creation operators,
\begin{equation}
    \hat{c}^\dagger_q = \sum_{i=1}^{N_s} U_{i,q} \hat{a}^\dagger_i, 
    \label{sptransform}
\end{equation}
where $N_s$ is the number of single-particle states in the space, and the adjoint for the annihilation operators. 
A general Slater determinant in second quantization can thus be written
$\hat{c}^\dagger_1 \hat{c}^\dagger_2 \ldots \hat{c}^\dagger_{N_p} | 0 \rangle$. 
We  represent this as a rectangular $N_s \times N_p$ matrix $\mathbf{\Psi}$
where  $N_p$ the number of occupying particles. The $q$th column of $\mathbf{\Psi}$
represents the expansion of  $\hat{c}^\dagger_q $ in the `original' basis.

The key operations in this representation are straightforward~\cite{loh1992stable,PhysRevC.48.1518}. The overlap between any two 
of these `Slater determinants' is itself a determinant:
\begin{equation}
    \langle \Psi_1 | \Psi_2 \rangle = \det \mathbf{\Psi}^\dagger_1 \mathbf{\Psi}_2. \label{overlap}
\end{equation}
Note that $\mathbf{\Psi}^\dagger_1 \mathbf{\Psi}_2$ is an 
$N_p \times N_p$ matrix. The determinant in Eq.~(\ref{overlap}) 
enforces antisymmetry (if you swap any two columns in $\mathbf{\Psi}_1$, 
the overlap in Eq.~(\ref{overlap}) is multiplied by -1).  
In fact, because of properties of the determinant, the matrix $U$ 
in Eq.~(\ref{sptransform}) need not even be unitary.

Similarly, any one-body operator $\hat{\rho}$ is represented by 
a square $N_s \times N_s$ matrix, as is its exponential, and 
the implementation of Thouless' theorem, Eq.~(\ref{eq:Thouless1}), is 
a straightforward matrix multiplication. Among other things, this 
allows one to apply the rotation operator, for example for angular 
momentum projection~\cite{Lauber2021}. Finally, as long as two Slater determinants are not exactly orthogonal to each other (and in practice, 
the overlap can be very small), one can compute matrix elements of 
one-body operators,
\begin{equation}
    \frac{
    \langle \Psi_1 | \hat{a}^\dagger_i \hat{a}_j | \Psi_2 \rangle
    }
    {
    \langle \Psi_1 | \Psi_2 \rangle
    }
    = \left ( \mathbf{\Psi_1}^\dagger 
    \frac{1}{\mathbf{\Psi}^\dagger_1 \mathbf{\Psi}_2 }
    \mathbf{\Psi}_2
    \right )_{ji},
\end{equation}
which can be generalized to two-body and higher matrix elements as 
well~\cite{loh1992stable,PhysRevC.48.1518}.

Next we turn to how we can use Thouless' theorem in Eq.~(\ref{eq:Thouless1}).
We want to implement Eq.~(\ref{Boltzmann}), at least for finite $\beta$. 
One can rewrite the one- plus two-body Hamiltonian as a one-body Hamiltonian $\hat{H}_1$
plus a sum of squares of one-body operators $\hat{\rho}_g$~\cite{PhysRevC.48.1518}, 
\begin{equation}
    \hat{H} = \hat{H}_1 + \frac{1}{2} \sum_g V_g \hat{\rho}_g^2, \label{eq:recoupled_H}
\end{equation}
where $V_g$ is just the appropriate coefficient. Consider the exponential 
of one of the terms, $\exp( - \beta \frac{1}{2} V_g \hat{\rho}_g )$.
We can use the Hubbard-Stratonovich transformation~\cite{PhysRevLett.3.77,stratonovich1957method,PhysRevC.48.1518}, which is just completing 
the square of a Gaussian integral, to write
\begin{equation}
    \exp \left ( - \beta \frac{1}{2} V_g \hat{\rho}^2_g \right) = 
    \sqrt{\frac{ \beta |V_g|}{2 \pi}} 
    \int_{-\infty}^\infty d\sigma_g \, e^{-\beta \frac{1}{2}|V_g| \sigma_g^2 }
    \exp \left( -\beta s_g |V_g| \sigma_g \hat{\rho}_g \right ), 
    \label{HS}
\end{equation}
where $s_g = 1$ if $V_g < 0$ and $s_g = i$ if $V_g > 0$.  The $\sigma_g$ are 
called auxiliary fields; Eq.~(\ref{HS}) replaces the exponential of a two-body 
operator by the integral over an auxiliary field of a one-body operator coupled to 
an auxiliary field. One needs an auxiliary field for each quadratic term 
in Eq.~(\ref{eq:recoupled_H}). Furthermore, because in general the $\hat{\rho}_g$ 
do not commute, one needs to carry out a Trotter-Suzuki approximation and break up the exponential in 
Eq.~(\ref{Boltzmann}) into a product of $N_t$ imaginary-time slices, 
\begin{equation}
    e^{-\beta \hat{H}} = \left ( e^{-\Delta \beta \hat{H}} \right )^{N_t}, \,\,\, \Delta \beta 
    = \frac{ \beta}{N_t}.
\end{equation}
which multiplies the number of necessary auxiliary fields by $N_t$. The resulting 
high-dimensional integral must then be evaluated by Monte Carlo sampling~\cite{PhysRevC.48.1518,koonin_1997_smmc}.

With these tools in place, the nuclear shell model could be written 
as an imaginary-time path integral~\cite{PhysRevC.48.1518,koonin_1997_smmc}. The general technique became known 
as auxiliary-field path integrals, and the application to the shell model 
known as Shell Model Monte Carlo (in parallel with `Quantum Monte Carlo').
Like many quantum Monte Carlo approaches, the Shell Model Monte Carlo (SMMC) is vulnerable to the famous sign problem. Certain schematic 
interactions such as attractive paring and attractive quadrupole-quadrupole 
interactions, can be free of the sign problem, which allows one to 
approximately tackle the many-body problem. Perhaps the most notable 
offshoot of the SMMC is the `Monte Carlo Shell Model,' which abandons 
the formal path integral but uses the same techniques to generate a basis. 
This is the topic of Section~\ref{sec:MCSM}.

\textit{On-the-fly algorithms.}
The introduction of Monte Carlo methods to the shell model did not halt further 
innovations to deterministic shell model codes. Of particular importance were on-the-fly algorithms \cite{caurier1999present} introduced by the Strasbourg group in the late 1980s and first implemented in the \textsc{Antoine} code.
Previously we noted that an $M$-scheme basis leads to a very sparse Hamiltonian matrix. But 
matrix elements of an $M$-scheme Hamiltonian, Eq.~(\ref{twobody_uncoupled}), are also highly 
duplicative, meaning the same value, up to a phase, appears many times; see discussion in ~\cite{johnson2013factorization}.
This can be easily understood in terms of spectators. As pointed out when discussing the
expression Eq.~(\ref{example_me}), any matrix element between two $M$-scheme Slater determinants 
must have identical sets of spectator bits, that is, the bits (occupied single-particle states) in both the initial and final Slater determinant not being operated on; the value of the matrix element depends upon only the non-spectator bits/single-particle states (up to a sign, which depends upon how many spectator states must be anticommuted past). Because there can be a large number of combinations of spectators, the number of matrix elements with the same value can be very large.

The ideal solution would be to loop over spectators for a specified matrix element. In practice, one can instead 
implement a partial loop over spectators.

To begin with, 
it is natural to write each basis Slater determinant $| \phi \rangle$ as a 
simple tensor product of a proton Slater determinant $| \phi^\pi \rangle$ and a neutron Slater determinant
$| \phi^\nu \rangle.$
This factorization alone 
is useful. Certain overall quantum numbers, such as total $M$ as well as total parity 
are fixed, that is, conserved. Consequently, for any basis Slater determinant, 
if $M_p$ is the $J_z$ value for the component proton Slater determinant and $M_n$ for 
the component neutron Slater determinant, we must have $M_p + M_n = M$. This is 
similarly true for parity, and one can generalize for a broad class of many-body truncations~\cite{johnson2018bigstick}.
This allows for a compact 
representation of the full basis. One does not need to store the full set of bit strings for 
each basis Slater determinant, but only to store separately the much smaller lists of 
bit strings for the proton and neutron Slater determinants, and their quantum numbers. 
By the quantum number selection rules for $M$ and parity (and truncations), one 
can efficiently reconstruct any and all basis states. 

This factorization can  be generalized to matrix elements of the Hamiltonian, as well as 
any other operator.
One separates the Hamiltonian $\hat{H}$ into a Hamiltonian that acts only on protons, $\hat{H}_p$, a  Hamiltonian that acts only on neutrons, $\hat{H}_n$, and the proton-neutron Hamiltonian $\hat{H}_{pn}$:
\begin{equation}
    \hat{H} = \hat{H}_p + \hat{H}_n + \hat{H}_{pn}.  
\end{equation}
Then the matrix 
element of the proton Hamiltonian,
\begin{equation}
    \langle \phi_1 | \hat{H}_p | \phi_2 \rangle = \langle \phi_1^\pi | \hat{H}_p | \phi_2^\pi \rangle \langle \phi_1^\nu | \phi_2^\nu \rangle = \langle \phi_1^\pi | \hat{H}_p | \phi_2^\pi \rangle \delta_{1\nu, 2\nu},
\end{equation}
can only be nonzero if both the initial and final neutron Slater determinants are the same.
Since the neutron $M_n$ and parity are fixed, so are the proton $M_p$ and parity. 
One needs to store the proton-only matrix elements, e.g., $\langle \phi_1 | \hat{H}_p | \phi_2 \rangle$, 
but these are block diagonal in $M_p$ and parity (handling truncations is slightly 
more complicated, but tractable). To apply $\hat{H}_p$, one looks up a proton-only matrix 
element,  loop over  neutron Slater determinants, and obtain 
hundreds or thousands of matrix elements in the full basis for the price of a single 
proton-only matrix element. Handling the neutron Hamiltonian $\hat{H}_n$ is similar.

The proton-neutron Hamiltonian $\hat{H}_{pn}$ is more involved but also leads to a 
significant factorization. 
Factorization reduces the need 
for storage of duplicative nonzero many-body matrix elements, making large-scale calculations practical on workstations and even laptops. 
Because of this, most widely-used and open-source
nuclear CI codes, including 
\textsc{Antoine}~\cite{caurier1999present}, \textsc{Bigstick}~\cite{johnson2013factorization,johnson2018bigstick}, and \textsc{KShell}~\cite{shimizu2013nuclear}, employ 
this kind of factorization, also known as a `on-the-fly' algorithm. 
The only $M$-scheme code with 
broad usage that stores all 
nonzero matrix elements is \textsc{MFDn}~\cite{maris2012large,sternberg2008accelerating}. 

As will be emphasized in Sec.~\ref{sec:simple.v.collective}, 
for the Lanczos algorithm and its variants and relatives, the main 
operation is matrix-vector 
multiplication. Thus, fast access of matrix elements is key.
In principle `on-the-fly' construction of matrix elements is slower than simply storing the nonzero matrix elements. Side-by-side comparisons, however, 
show the difference is no more than a factor of four, and if one turns to block Lanczos, where one multiplies a block of vectors rather than a single vectors~\cite{shimizu2019thick}, one can amortize the cost of recreating a matrix element~\cite{zbikowski2023bootstrapped}, catching up to storage algorithms in speed. 
(In fact, one can gain additional speed by arranging the algorithm to have improved memory locality.) The price one pays, naturally, is the more complex algorithm to reconstruct the matrix elements on-the-fly.

\subsection{
 2000s: The no-core shell model and its competitors}

Although the shell model continued to be used through the end of the twentieth century, 
for nearly two decades it ran the risk of being marginalized as being merely parameterized 
phenomenology. Shell model practitioners of course disagreed, but the history is useful to 
recall. 

The nucleon-nucleon force has a strongly repulsive component at short distances, often 
referred to as a hard core. As short range $\rightarrow$ high momentum, the hard core 
strongly connects low-momentum and high momentum states; in a shell model basis, 
this connects orbitals in low- and high-lying shells. 
Thus, for practical calculations  bare interactions must be renormalized in order to account for configurations outside the model space, for example through perturbation
theory~\cite{barrett2013ab,barrett1973:micro-theory-effective-interactions} 
often in the framework of the Brueckner-Bethe-Goldstone $G$-matrix~\cite{RingSchuck1980}.
But in the 1970s, even as shell-model technology was taking off, 
careful analyses showed that such perturbative calculations would generically
run into difficulties~\cite{barrett1970higher,schucan1973perturbation}.

The failure of perturbation theory in the face of intruders caused an epistemological crisis~\cite{barrett1975effective} in nuclear shell model approaches: if perturbative expansions failed, how could one rigorously derive shell-model interactions from microscopic data such as nucleon-nucleon scattering phase shifts, rather than fitting to many-body spectra? Because of this, the nuclear shell model limped on primarily as an empirical/phenomenological method for nearly two decades. 
(A modern alternative to perturbation theory is the similarity renormalization group~\cite{PhysRevC.75.061001} and 
the related in-medium similarity renormalization group (IMSRG)~\cite{hergert2016medium}, which soften the interaction by reducing the 
matrix elements between low/high momentum states and low/high shell model orbitals, respectively.)

It was the introduction of the no-core shell model~\cite{barrett2013ab,PhysRevC.62.054311} (NCSM, also called no-core configuration-interaction) that revived nuclear configuration-interaction as a potent tool with a rigorous \textit{ab initio} basis. Because the NCSM from the very beginning includes, in principle, all excitations, and those excitations are handled nonperturbatively, the 
original intruder crisis went away  (or rather, since there is no core, there can be no particle-hole excitations to cause trouble).

At the same time, high-quality interactions had been developed, meaning they were accurately fit 
to nucleon-nucleons scattering data, as well as other constraints from few-body systems. 
A prominent early example was the Argonne V18 interaction~\cite{PhysRevC.51.38}, as well as the Bonn potentials~\cite{PhysRevC.63.024001}.
While these reproduced few-body data to near perfect statistical precision, the form of the interactions 
arguably had an \textit{ad hoc} character. Argonne V18 was mostly local, Yukawa-like potentials, 
suitable for real-space diffusion quantum Monte Carlo calculations~\cite{PhysRevC.36.2026,lynn2019quantum}, while the 
Bonn potentials were, at least initially, built upon meson-exchange models. While physics motivated 
the forms of these interactions, there was no systematic external criterion for choosing what terms to 
include and which to leave out.

This faintly unsatisfactory situation changed with the advent of effective (field) theories~\cite{hammer2020nuclear}. Effective  theories argue that all theories have a natural range of resolutions, that is, momentum or length scales. This view in turns allows one to systematically 
construct Lagrangians as a power series in $p/\Lambda$, where $p$ is the relative momentum and 
$\Lambda$ is some momentum scale. 

The NCSM and effective field theories together helped to reinvigorate low-energy nuclear structure. 
Furthermore, with more rigorously sourced interactions, other powerful methods came into play. Two examples are coupled clusters~\cite{hagen2014coupled}, and 
the valence-space in-medium similarity renormalization group~\cite{PhysRevC.102.034320,hergert2016medium}. These approaches and others  have vastly expanded the range of \textit{ab initio} calculations, beyond what can be approached with the no-core shell-model, with the caveat that results are often limited to  ground state properties.

Nonetheless, configuration-interaction methods remain an important tool. While they suffer the curse of dimensionality, they retain important advantages: it is not much more expensive to generate low-lying states as it is to construct the ground state; they can handle vastly different forces and do not rely upon, for example, local forces; they work well away from shell-closures; and, crucially, by having an 
explicit representation of the wave function, they lends themselves well to detailed analyses of structure.

\section{   The
     tug-of-war between simplicity and collectivity}

\label{sec:simple.v.collective}

Many discussions of configuration-interaction calculations implicitly or explicitly conflate  the basis dimension with tractability. 
While a huge basis dimension will clearly affect the tractability, it is not the only consideration. This should be clear from the matrix eigenvalue equation,
\begin{equation}
  \sum_j H_{ij} c_j = E c_i.  
\end{equation}
The basis dimension only measures the storage of the vector amplitudes $\{ c_i \}$.  But one also needs to calculate, and in many cases store, the  \textit{nonzero} Hamiltonian matrix elements $H_{ij}$. 

In $M$-scheme calculations, the Hamiltonian matrix is very sparse, on the order of one nonzero matrix element out of a million, and those matrix elements are relatively cheap to compute. $J$-scheme bases have smaller dimensions, by one or two orders of magnitude, 
and symmetry-adapted bases have even smaller dimensions depending upon the truncation. 
The number of nonzero matrix elements, however, actually \textit{increases}. 
This was studied in the no-core case of $^{12}$C, in an $N_\mathrm{max}=8$ space~\cite{dytrych2016efficacy}. Here the $M=0$ basis dimension is 600 million, 
with 500 billion nonzero matrix elements, or a sparsity of $1.4 \times 10^{-6}$.
The $J=0$ subspace has a dimension of only 20 million, but it has 950 billion nonzero matrix 
elements, more than the $M=0$ space, corresponding to a sparsity of $2.4 \times 10^{-3}$.
An example truncated $J=0$ SU(3) basis using only select irreps has a dimension of 2.8 million, 
but still has a hundred billion nonzero matrix elements. SU(3) has a greater advantage for higher $J$ (and for larger model spaces): the corresponding $J=4$ space has dimensions of 90 million, and in the $J$-scheme 
basis 30 trillion nonzero matrix elements, while the truncated SU(3) basis for $J=4$ has a dimension of 9 million and 1.7 trillion nonzero matrix elements.
Furthermore, computing matrix 
elements in the $J$-scheme or a symmetry-adapted scheme is significantly more expensive than in the $M$-scheme. Of course, symmetry-adapted schemes are nonetheless very useful in cases where a traditional $M$-scheme calculation has intractable basis dimensions, and the key physics is dominated by a very few irreps.

The takeaway message here is that reducing the basis dimension comes at a cost, 
an increase in the density of the nonzero many-body matrix elements, and the increased 
expense in computing those matrix elements. One should therefore seek bases whose elements 
contain enough collectivity--enough physics--so that the benefits overcome the costs. 
Symmetry-adapted bases have successfully accomplished this in many light and medium-light nuclear cases, based upon the empirical observation that the wave functions in such cases are dominated by a few irreps. 
In the rest of this paper, we consider three approaches which construct 
bases using the Hamiltonian, or some part of it.

\section{Monte Carlo shell model and its extension}
\label{sec:MCSM}


\subsection{Monte Carlo shell model}

\subsubsection{Introduction of the MCSM  and stochastic sampling}

The MCSM was proposed in 1995 by the Tokyo shell-model group \cite{honma_qmcd_1995_PhysRevLett.75.1284,otsuka_2001_ppnp} based on the auxiliary-field Monte Carlo technique of the SMMC \cite{koonin_1997_smmc} to overcome the limitation of the conventional Lanczos diagonalization.
At that time, this method was called the quantum Monte Carlo diagonalization method, and a few years later, renamed the Monte Carlo shell model (MCSM).
In the SMMC, the shell-model wave function is described stochastically employing the Hubbard-Stratonovich transformation  in Eq.(\ref{HS}). 
While  shell-model CI calculations captures all correlations within a limited space, a mean-field calculation with symmetry projection can reproduce well  the yrast band in a large single-particle space.
It is therefore natural to approximate the shell-model wave function by a linear combination of symmetry-projected mean-field wave functions, an idea that will also be tackled in the next section.

In the MCSM,  candidate basis states are generated based on the zero-temperature formalism borrowed from the SMMC,
\begin{equation}
    |\phi(\sigma)\rangle = \prod_n  e^{-\Delta \beta h(\sigma_n)}|\phi_{\rm HF} \rangle ,
    \label{eq:it_mcsm}
\end{equation}
where $|\phi_{\rm HF}\rangle$ is a Hartree-Fock (HF) or  quadrupole-constrained Hartree-Fock wave function.
While in the SMMC the ground state is described stochastically by a Monte Carlo sampling over the $|\phi(\sigma)\rangle$, in the MCSM  the Hamiltonian matrix is diagonalized in the subspace spanned by $|\phi(\sigma)\rangle$, which is parametrized by the set of auxiliary fields $\{\sigma\}$.
Note that $h(\sigma)$ is a one-body operator and thus $|\phi(\sigma)\rangle$ is kept as a Slater-determinant form thanks to the Thouless theorem \cite{otsuka_2001_ppnp}.
Many candidates are generated by the auxiliary-field technique and only those that lower the energy (or the summed energies of target states) are adopted, until the number of basis states reaches a few hundred.
For further optimization, the ``refinement'' process was introduced, in which a small fluctuation with random numbers $\Delta \sigma$ is added as $\sigma \rightarrow \sigma + \Delta \sigma$ and is accepted if the energy decreases to improve the selected basis state \cite{MCSM2012}.
A similar framework based on the auxiliary field technique was developed independently in condensed matter physics and called the path integral renormalization group method \cite{kashima2001path}.

In the early stages of the MCSM, the wave function is described as a linear combination of unprojected Slater determinants, and later the angular-momentum and parity projections were introduced.
Around 2010-2012, a gradient-based minimization and energy-variance extrapolation were introduced in the MCSM framework, called the advanced MCSM. 
In this version, the MCSM basis states are determined by minimizing the energy of the angular-momentum, parity-projected, superposed Slater determinants utilizing the conjugate gradient method, which is discussed further in the next subsection.

The MCSM wave function is written as a linear combination of the projected deformed Slater determinants as 
\begin{equation}
    |\Psi^{(N_b)} \rangle = \sum_{k=1}^{N_b} \sum_{K=-J}^{J} f_{kK} P^{J\pi}_{MK} | D_k \rangle, \qquad |D_k\rangle = \prod_i \left( \sum_j D^{(k)}_{ji} c^\dagger_j \right)| - \rangle
    \label{eq:mcsmwf}
\end{equation}
where $|-\rangle$ is an inert core and $c^\dagger$ is a creation operator of the single-particle state $j=(n_j,l_j,j_j,m_j,t_{zj})$. 
$P^{J\pi}_{MK}$ is the angular-momentum (and parity) projector \cite{RingSchuck1980}. 
$|D_k\rangle$ is the $k$-th basis state parametrized by $D^{(k)}_{ji}$, 
which are generated by Eq.~(\ref{eq:it_mcsm}) and subsequent refinements.
The coefficients of the linear combination $f_{kK}$ and its energy expectation value $E^{(N_b)}$ are determined by solving the Hill-Wheeler equation, or  generalized eigenvalue problem, as
\begin{equation}
 \sum_{k'=1}^{N_b}\sum_{K=-J}^{J} H_{kM, k'K} f_{k'K} = E^{(N_b)} \sum_{k'=1}^{N_b}\sum_{K=-J}^{J} N_{kM,k'K} f_{k'K}, 
 \label{eq:hillwheeler}
\end{equation}
\begin{equation}
    H_{kM,k'K} = \langle D_k | H P^{J\pi}_{MK} | D_{k'} \rangle,  \qquad  N_{kM,k'K} = \langle D_k | P^{J\pi}_{MK} | D_{k'} \rangle 
    \label{eq:mele} .
\end{equation}
When the basis states are variationally optimized after the projection, the summation over $K$ can be restricted to a single value, e.g. $K=J$, so that the dimension of the eigenvalue problem is reduced \cite{gao2022variation}.
The matrix elements in Eq.(\ref{eq:mele}) can be calculated 
efficiently~\cite{utsuno2013efficient}. 
In many studies including the projected generator-coordinate method (GCM), the discretized integral points of the Euler angles to perform the angular-momentum projection are taken based on the Gauss-Legendre quadrature. 
This quadrature would be efficient if the wave function is close to being axially symmetric along the $z$-axis, but in the variation after projection (VAP) intrinsic triaxial deformation tends to be enhanced \cite{Hayashi1984} and the basis state is not necessarily aligned with the $z$-axis; in such cases the Lebedev quadrature was found to be the most efficient for precise projection \cite{shimizu2023so3quadrature}.

\subsubsection{Gradient-based optimization}

Since the MCSM wave function is written as a superposition of symmetry-projected Slater determinants, Eq. (\ref{eq:mcsmwf}), the energy is a function of two sets of variables: the mixing coefficients $f_{kK}$, which are determined  by the Hill–Wheeler equation in Eq.~(\ref{eq:hillwheeler}), and the parameters $D^{(k)}$ of the Slater determinant. The gradient of the projected energy 
with respect to $D^{(k)}$,
namely $dE^{(N_b)}/d D^{(k)*}_{ji}$, 
can be evaluated analytically \cite{shimizu2012variational} as shown in Eq.~(\ref{Brioullin}). This makes it possible to determine the basis states deterministically by  VAP on top of the stochastic sampling.

Historically, the VAMPIR (Variation After Mean Field Projection In Realistic model spaces) was proposed in 1984 by the T\"{u}bingen group and applied to $sd$-shell nuclei \cite{schmid1984hartree,schmid2001large}, and extended to several projected vacua determined successively (FED VAMPIR) \cite{Schmid1989}.
Its wave function is a linear combination of the projected quasi-particle vacua and the basis state is optimized sequentially.
Its symmetry-unrestricted version, the general complex FED VAMPIR, described the ground state of $^{56}$Ni in the full $pf$ shell within 76 keV of the exact energy \cite{Hjelt2002vampir}, which is almost the same precision as the MCSM result at that time \cite{otsuka_2001_ppnp}.

An early attempt to optimize multiple projected Slater determinants with the steepest descent method was performed in a few-dimensional approximation  by M. Honma \textit{et al.} in 2002 \cite{Honma2002FDA}, which was introduced to construct the GXPF1 interaction for $pf$-shell nuclei \cite{honma2002effective}.
The hybrid multi-determinant (HMD), suggested in 2006 by Puddu, uses the Broyden-Fletcher-Goldfarb-Shanno (BFGS) method to optimized the Slater determinants \cite{puddu2006hybrid}.
In the MCSM framework, the conjugate gradient method has been used for further optimization of the stochastically sampled Slater determinants since 2012 \cite{shimizu2012variational}.
A sophisticated optimization using the exact Hessian was achieved in 2017 by Gao and collaborators \cite{Gao2017_PhysRevC.95.064307,Gao2018_PhysRevC.98.021301}, whose approach was later called the variation-after-projection shell model (VAPSM) \cite{Chen2026CPC}.
A refined VAP strategy with a limited-memory BFGS has been employed in the DNO-SM framework in 2026 \cite{DNO2026vapSlater}, to be discussed in more detail in the next section. 
Since the total computational cost grows proportional to the number of the basis states squared and reducing the number as much as possible is advantageous, most of the methods eventually resort to the gradient-based optimization at the last stage, although they differ in the form of the basis states, in the initial states, and in the optimization strategy.

Such multi-determinant optimization has also been applied in the nuclear density functional theory \cite{Matsumoto2023,Matsumoto2025} and in the antisymmetrized molecular dynamics \cite{Myo2023} although the variation is performed without the angular-momentum projection. The VAMPIR approach has also been applied to the Hubbard model \cite{RodriguezGuzman2012}, and the few-determinant and resonating Hartree-Fock approaches with symmetry projection were applied in quantum chemistry \cite{JimenezHoyos2013}.

A common difficulty of these multi-determinant approaches is that the optimization becomes increasingly difficult as the number of basis states grows. A newly added basis state is only weakly coupled to the wave function already fixed, so that the energy gain per basis state decreases and the energy surface becomes flat with respect to its variational parameters; the gradient is then small and the minimization tends to stagnate \cite{Hjelt2002vampir,puddu2006hybrid}.
The basis states also tend to become nearly linearly dependent, and the norm matrix in Eq.~(\ref{eq:mele}) becomes ill-conditioned. 
Moreover, the smaller energy gain requires a more accurate angular-momentum projection with more quadrature points, which further increases the computational cost.
An efficient and robust optimization algorithm is therefore one of the major challenges of these methods, leading to the various strategies described above.

\begin{figure}[htbp]
    \centering
    \includegraphics[width=0.5\linewidth]{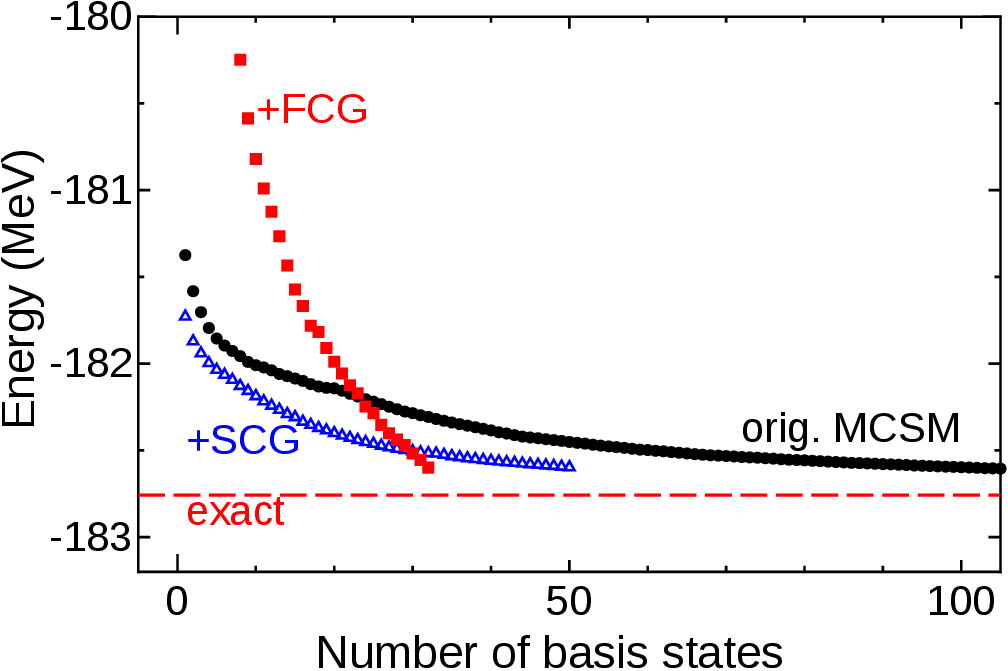}
    \caption{MCSM energies of $^{72}$Ge against the number of basis states. 
    The black circles, blue open triangles, and red squares denote the MCSM results with stochastic sampling (orig. MCSM), sequential CG optimization (SCG), and full optimization (FCG), respectively.
    Taken from Ref.~\cite{MCSM2012} licensed under CC BY 3.0.
    }
    \label{fig:ge72mcsm}
\end{figure}

In the MCSM, two conjugate gradient (CG) optimization strategies have been investigated:
a sequential one (SCG), in which basis states are added one by one and only the newly added state is optimized, and a simultaneous one (FCG), in which all basis states are optimized together. The simultaneous optimization yields the lowest energy for a given number of basis states, while its cost per iteration grows quadratically with that number.

Figure \ref{fig:ge72mcsm} displays the convergence patterns of the MCSM with and without these optimizations.
The shell-model calculation is for $^{72}$Ge assuming the $^{56}$Ni inert core, the $f_5pg_9$ model space and the JUN45 interaction \cite{jun45}.
The $M$-scheme dimension reaches 1.4$\times 10^8$, which is tractable by the conventional Lanczos diagonalization method and in practice the exact shell-model energy, shown as the red dashed line, was calculated by the \textsc{Kshell} code \cite{shimizu2019thick}.
The black circles show the MCSM energies against the number of the projected Slater determinants, $N_b$, generated by the auxiliary-field technique and carefully selected to lower the energy. 
The blue triangles show the energy convergence utilizing the conjugate gradient method to optimize a new basis every time the basis is added sequentially (SCG).
It reaches a similar accuracy to the original MCSM method with half the number of bases.
The red squares show the result with full optimization (FCG): the number of the basis states is fixed at 32, and all the basis states are optimized simultaneously with respect to the energy. The FCG energy with a few basis states is higher than those from  other methods using more basis states; but among all methods using 32 basis states,
FCG provides the lowest energy, while being computationally the most expensive.
This simultaneous optimization is similar to the resonating Hartree-Fock method \cite{Fukutome1988} in quantum chemistry and is also employed in the HMD and DNO-SM methods.
In practice,  sequential optimization  (SCG in Fig.~\ref{fig:ge72mcsm}) is usually adopted in the MCSM, because it is computationally cheaper and well suited to  extrapolation.

In  practical MCSM calculations,  variation after angular-momentum projection demands significant computational resources; efficient usage of  massively parallel computation is essential. Thus, the MCSM code was developed for massively parallel computation from the early stage of the MCSM development and was later rewritten as an advanced version \cite{MCSM2012}. 
The calculation is parallelized at the matrix-element level; within each element, it is further parallelized by distributing the discretized integral points for the integration \cite{shimizu2017physicascripta}. 

\subsubsection{Energy-variance extrapolation}

The convergence of the energy can be slow with respect to the number of the basis states, providing only a  variational upper bound.
In addition, energy convergence does not guarantee a global minimum.
To go beyond variational calculations, the energy-variance extrapolation method  estimates the full-space energy eigenvalue. 
This approach was suggested in condensed matter physics around 2000 \cite{sorella2001generalized,kashima2001path}.  
In 2003, it was imported to  nuclear shell-model calculations with the conventional particle-hole truncation in Ref.~\cite{mizusaki2003precise}, 
and also applied to the No Core Shell Model in 2004 \cite{zhan2004extrapolation}.
It was incorporated in the advanced MCSM framework in 2010 and enables us to better estimate the energy  beyond the variational upper bound \cite{shimizu2010novel}.

\begin{figure}[htbp]
    \centering
    \includegraphics[width=0.7\linewidth]{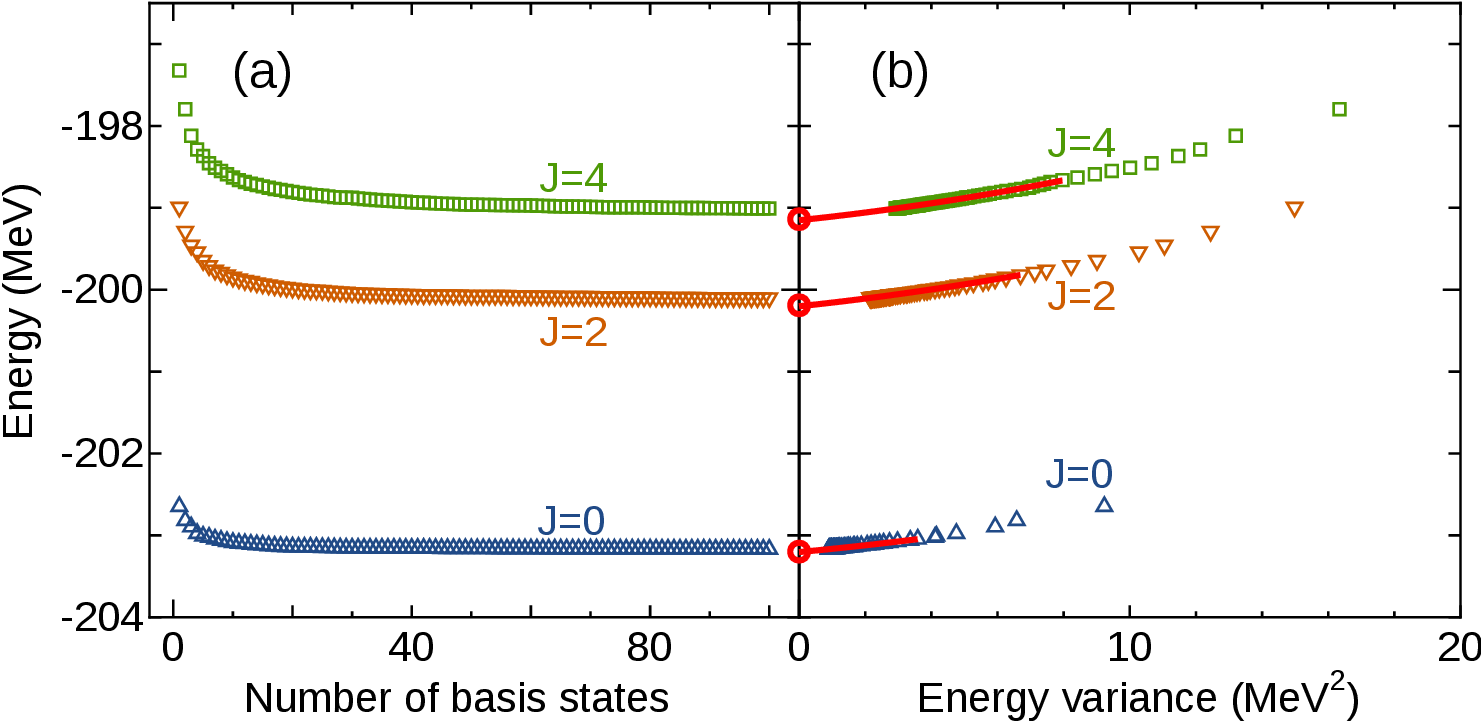}
    \caption{(a) MCSM energies of the $0^+_1$, $2^+_1$, and $4^+_1$ states against $N_b$ and (b) those against the energy variance.
    The red line shows a fitted curve for the points and the red circles on the $y$-axis show the exact shell-model energies.
    Taken from Ref.~\cite{shimizu2017physicascripta}.
    }
    \label{fig:eve}
\end{figure}

The energy variance of the MCSM wave function is defined as
\begin{eqnarray}
    \Delta H^2 = \langle \Psi ^{(N_b)}| H^2 |\Psi^{(N_b)}\rangle - \langle \Psi^{(N_b)} | H |\Psi^{(N_b)}\rangle^2. 
\end{eqnarray}
Here $H$ is a two-body shell-model Hamiltonian, so that $\langle H^2  \rangle$ is the expectation value of a four-body operator, which is computational intensive. 
The efficiency can be improved employing the separability of $H^2$~\cite{shimizu2017physicascripta}.
The energy variance is non-negative, becoming zero if the MCSM wave function is an  eigenstate of the Hamiltonian. Thus, it is a good measure of the deviation of MCSM wave function from an exact eigenstate. 
As the number of basis states $N_b$ increases and the MCSM wave function is gradually improved, the energy variance approaches zero.
As an example, Fig.~\ref{fig:eve} presents the MCSM energies of the $0^+_1$, $2^+_1$, and $4^+_1$ states of $^{56}$Ni, obtained with the FPD6 interaction \cite{Richter1991FPD6} in the $pf$-shell model space, together with their energy variances. The convergence of the energies as a function of $N_b$ is plotted in Fig.~\ref{fig:eve}(a):
as $N_b$ increases, the energy decreases, albeit gradually, and it is difficult to extrapolate the energy to the full space limit, where $N_b$ reaches the $J$-scheme dimension of  $1.5\times 10^7$. Alternatively,
Figure \ref{fig:eve}(b) plots the MCSM energy against the energy variance. As the energy decreases, the energy variance also decreases and   approaches zero (here the $y$-axis). The points are fitted by a second-order polynomial and the exact energy can be estimated as the $y$-intercept of the fitted curve, agreeing precisely with the exact shell-model energies. 
Even when the extrapolation is unreliable, the energy variance itself serves as a measure of the accuracy of the MCSM wave function.

\subsubsection{Achievements}

\begin{figure}[htbp]
    \centering
    \includegraphics[width=0.7\linewidth]{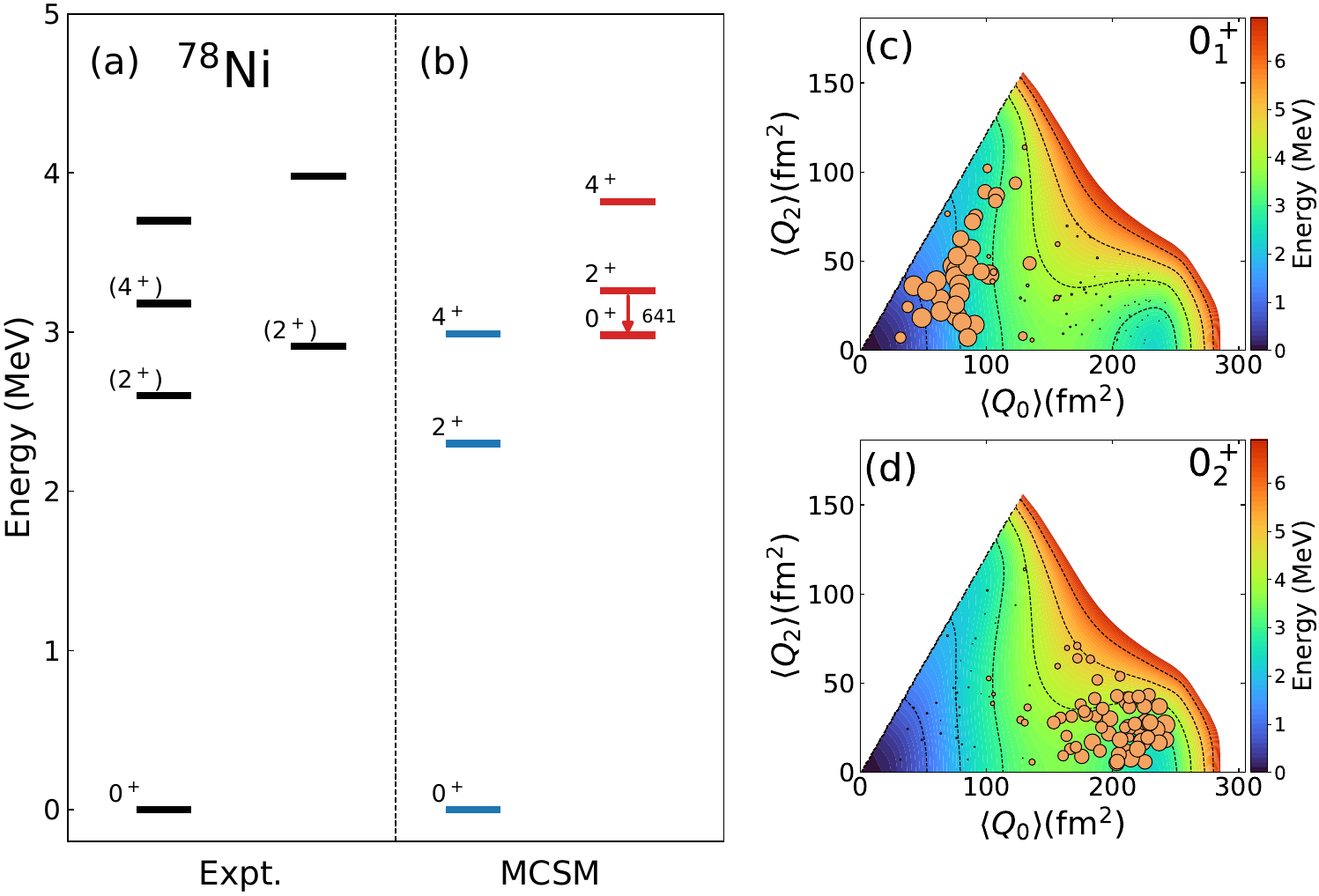}
    \caption{Low-lying states of $^{78}$Ni. Energy levels of the experiment (a) \cite{Taniuchi2019Ni78},  levels of the MCSM result (b), $T$-plot of the ground state (c), and $T$-plot of the $0^+_2$ state (d) by the MCSM. 
    Revised figure from Ref.~\cite{kumar2026probing} lincensed by CC BY 4.0.
    }
    \label{fig:78ni}
\end{figure}

An early triumph of the MCSM was to reveal the nuclear structure of $^{56}$Ni and its shape coexistence at a time  when  exact diagonalization without truncation was not feasible~\cite{mizusaki1999shape}. The shell-model description of the shell-evolution of neutron-rich nuclei is another milestone \cite{utsuno1999varying,tsunoda2014novel}.
Later, the shape phase transition of Zr isotopes \cite{togashi2016quantum} and Sn isotopes \cite{togashi_Sn_2018} were discussed.

One of the recent breakthroughs of  shell-model studies is the \textit{ab initio} construction of shell-model Hamiltonian. 
The MCSM enables us to investigate the neutron-rich nuclei using the EEdf1 interaction, whose two-body matrix elements were derived in an \textit{ab initio} way, with full $sd$- and $pf$-shells model space \cite{tsunoda2017exotic,tsunoda2020impact}.
The MCSM can also be employed using the valence-space in-medium similarity renormalization group (VS-IMSRG) approach, in which the shell-model Hamiltonian and effective operators are derived  from an \textit{ab initio} methodology~\cite{PhysRevC.102.034320}.
In Ref.~\cite{kumar2026probing}, the shell evolution of neutron-rich nuclei near $^{78}$Ni was investigated employing the MCSM and the VS-IMSRG-based interaction.
Figures \ref{fig:78ni} (a) and (b) show the level schemes of $^{78}$Ni. The MCSM results  reproduce well the excitation energies of the ground-state and excited bands showing the shape coexistence.

Since any conventional shell-model wave function is defined in the lab frame, it is difficult to directly discuss intrinsic properties. In the MCSM framework, the Slater-determinant basis states before projection can be analyzed using the so-called $T$-plots~\cite{tsunoda2014novel}.
As an example, Figures \ref{fig:78ni} (c) and (d) show the $T$-plot of the $0^+_1$ and $0^+_2$ states of $^{78}$Ni. The contour lines are from  quadrupole-constrained Hartree-Fock calculations with the same shell-model Hamiltonian. The lines show two minima at spherical shape and prolate deformation. The position and size of the circles represent the intrinsic quadrupole deformation and the overlap probability of each MCSM basis state before projection with the resultant MCSM wave function, respectively. In the $T$-plot of the $0^+_1$ state, large circles cluster at small $\langle Q_0 \rangle$ (equivalent to small $\beta$) along the oblate line, meaning the state is dominated by nearly spherical shapes mixed with oblate deformation. On the other hand, the circles of the $0^+_2$ state distribute around the prolate line at larger deformation. Thus, the shape coexistence is clearly visible.

Type-II shell evolution, in which the shell structure changes depending on the configuration within the same nucleus, was introduced on the basis of the MCSM study of  Ni isotopes \cite{tsunoda2014novel}, and the predicted shape coexistence was later confirmed experimentally in $^{66}$Ni \cite{Leoni2017Ni66} and $^{96}$Zr \cite{Kremer2016Zr96}. The MCSM has further been applied to heavier nuclei, for example to  shape staggering of the Hg isotopes \cite{Marsh2018Hg}.

The MCSM has also been applied to no-core shell model calculations for $p$-shell nuclei using the $e_\textrm{max}$ truncation, with $e_\textrm{max}$ being the maximum number of the single-particle orbits $2n+l$. 
Energy-variance extrapolation enables us to estimate the exact shell-model energy within a given $e_\textrm{max}$ model space; then, the energy as a function of $e_\textrm{max}$ can be extrapolated to $e_\textrm{max}\rightarrow \infty$.
The no-core MCSM study of $p$-shell nuclei started with an $e_\textrm{max}=3$ model space in 2012 \cite{liu2012no}, and extended to $e_\textrm{max}=4$ \cite{abe2012benchmarks}, and $e_\textrm{max}=6$ in 2021 \cite{abe2021ground}.
Currently,  MCSM calculations in an $e_\textrm{max}=7$ model space are under way. 
The MCSM framework enables us to determine the density profile of an intrinsic wave function, defined as 
\begin{equation}
    |\Psi^\textrm{int} \rangle = \sum_{k=1}^{N_b}f_k R(\Omega_k) |D_k \rangle,  
\end{equation}
which is the wave function before projection for a $J = 0$ state.
$R(\Omega_k)$ is a rotation operator whose Euler angles $\Omega_k$ are determined so that the overlap probability between different basis states is maximized and each basis is oriented in the same direction \cite{shimizu2017physicascripta}. 
This is understood by analogy with the mean-field approximation: the angular-momentum-projected wave function is expressed in the laboratory frame, whereas the wave function before projection is regarded as an intrinsic wave function defined in the body-fixed frame.
Based on this technique, the $\alpha$ clustering of the ground and Hoyle states of the $^{12}$C nucleus was investigated in an \textit{ab initio} calculation~\cite{otsuka2022alpha}.

\subsection{Quasi-particle vacua shell model}

The linear combination of a limited number of the projected Slater determinants tends to overestimate the moment of inertia, namely to underestimate of the $2^+$ excited energy, because of the insufficient description of pairing  (e.g. \cite{shimizu2022mdpi}). 
This problem is more serious in medium-heavy nuclei since the pairing correlation plays a more important role than in light nuclei as the density of the single-particle states increases.
As an extension of the MCSM, we replace the Slater determinants by the number-projected quasi-particle vacua to incorporate  pairing correlations efficiently. This framework is named quasi-particle vacua shell model (QVSM). 
It is the superpostion of states founds by  variation after projection of angular-momentum, parity, and number using the conjugate gradient method as in the MCSM;  the initial states are taken randomly, however, and not generated employing auxiliary-fields. 
(Two alternate approaches to the thorny issue of pairing in presented in Sections~\ref{sec:DNO} and \ref{sec:wea}.)

\begin{figure}[htbp]
    \centering
    \includegraphics[width=0.5\linewidth]{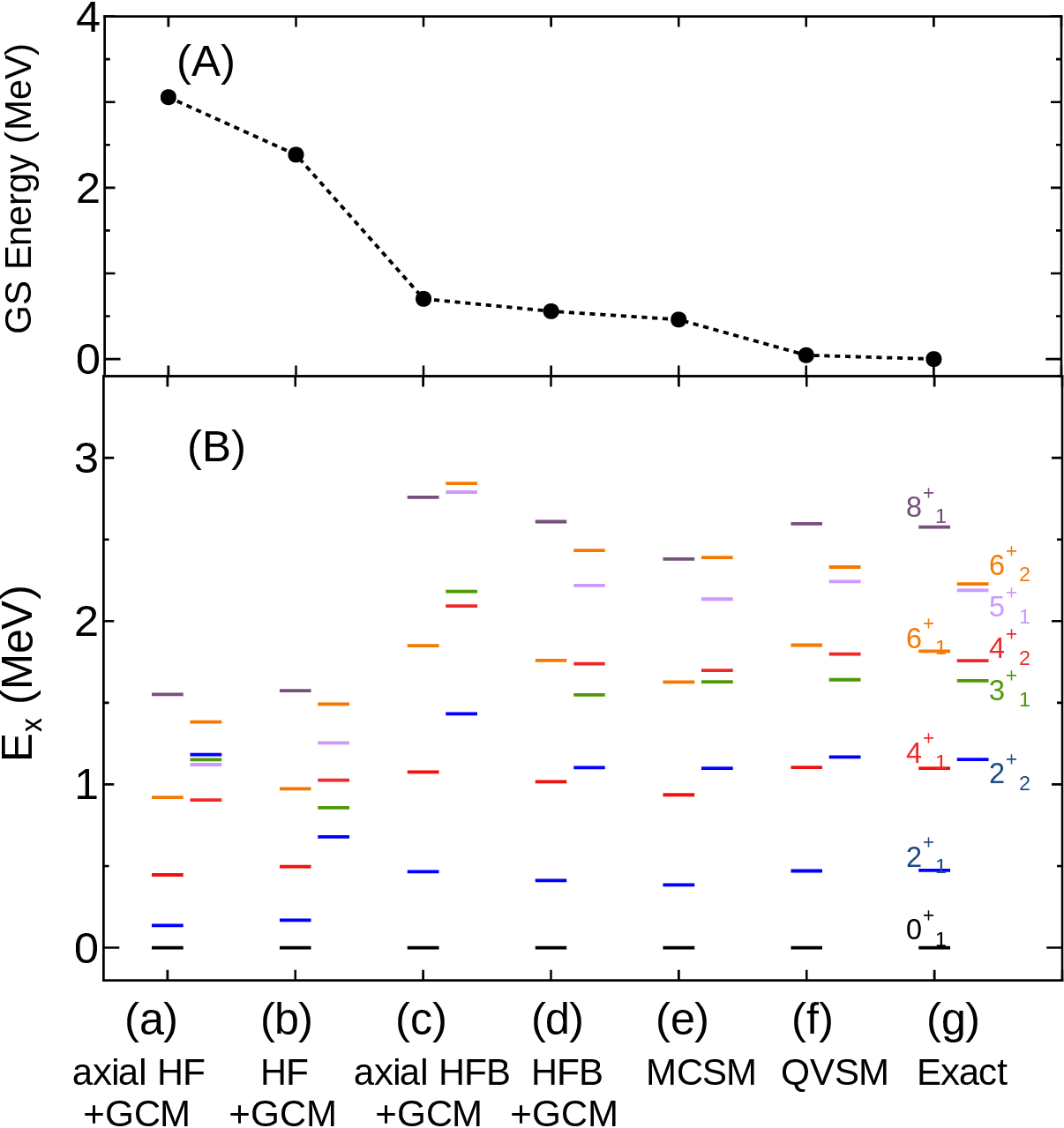}
    \caption{(A) Ground-state energies relative to the exact one and (B) excitation spectra of $^{132}$Ba with the SN100PN interaction \cite{sn100pn} by various multi-determinant techniques. See the main text for details. Taken from Ref.~\cite{shimizu2022mdpi} licenced by CC BY 4.0.
    }
    \label{fig:132Ba}
\end{figure}

The QVSM wave function is written as
\begin{equation}
    |\Psi^{(N_b)}\rangle = \sum_{k=1}^{N_b} \sum_{K=-J}^J f_{kK} P^{J\pi}_{MK} P^Z |\phi_k^{(\pi)} \rangle \otimes P^N | \phi^{(\nu)}_k \rangle ,
\end{equation}
where $| \phi^{(\pi)}_k \rangle$ and $| \phi^{(\nu)}_k \rangle$ are the quasi-particle vacua of protons and neutrons, respectively. $P^Z$, and $P^N$ are the number projection operator for protons and neutrons, respectively, and $f_{kK}$ is determined by solving the generalized eigenvalue problem like the MCSM. The proton-neutron-pair quasi-particle is not included unlike the complex VAMPIR method since we mainly focus on neutron-rich nuclei.
Each basis state is determined to minimize the energy eigenvalue of the angular-momentum-projected, parity-projected, number-projected, superposed wave function sequentially in the same manner as the SCG of the MCSM.
While the Neerg\r{a}rd-W\"{u}st method \cite{neergaard1983calculation} and Onishi formula \cite{RingSchuck1980} were employed to evaluate the overlap between two quasiparticle vacua in the VAMPIR method, for numerical stability the QVSM adopts the Pfaffian method~\cite{robledo2009sign}.
In nuclei heavier than Sn, the QVSM usually shows better performance than the MCSM~\cite{shimizu2022mdpi}.

As a benchmark test for various approximation methods, we present shell-model results of the low-lying spectra of $^{132}$Ba with the SN100PN interaction \cite{sn100pn} in Fig.~\ref{fig:132Ba}. The model space are the orbitals between magic numbers 50 and 82, that is, the $0g_{7/2}, 1d_{5/2}, 1d_{3/2}, 2s_{1/2}$, and $0h_{11/2}$ orbitals, for both  protons and neutrons. The $M$-scheme dimension is $2.0 \times 10^{10}$, which is tractable using the \textsc{Kshell} code \cite{shimizu2019thick}.
Fig.~\ref{fig:132Ba} compares a portfolio of variational methods under the same shell-model Hamiltonian. 
While the models are detailed in Refs.~\cite{shimizu2021GCM,shimizu2022mdpi}, we found that the axial HF+GCM and axial Hartree-Fock-Bogoliubov+GCM (HFB+GCM) calculations \cite{shimizu2021GCM} fail to describe the quasi-$\gamma$ band consisting of the $2^+_2$, $3^+_1$, $4^+_2$, $5^+_1$, and $6^+_2$ states, which demonstrates the importance of triaxial deformation.
Two Hartree-Fock GCM results (a) and (b) in Fig.~\ref{fig:132Ba} show rather compressed level schemes because of the underestimation of the pairing correlations. 
The axial HFB+GCM result (c) reproduces the exact yrast levels reasonably well, but places the quasi-$\gamma$ band too high, whereas the HFB+GCM result (d), allowing for triaxiality, reproduces the exact levels including the quasi-$\gamma$ band.
The MCSM result with 50 basis states (e) successfully reproduces the level scheme of the exact diagonalization, and the MCSM ground-state energy is close to the exact one (g) with 460 keV difference. 
The QVSM result with 30 basis states (f) reproduces both the level schemes and the ground-state energy with 46-keV difference. 
Benchmark calculations of  projected GCM against exact diagonalization have also been reported in Refs.~\cite{shimizu2021GCM,Bally2019PF_PhysRevC.100.044308,Bally2019SD_PhysRevC.104.054306}.

\begin{figure}[htbp]
    \centering
    \includegraphics[width=0.5\linewidth]{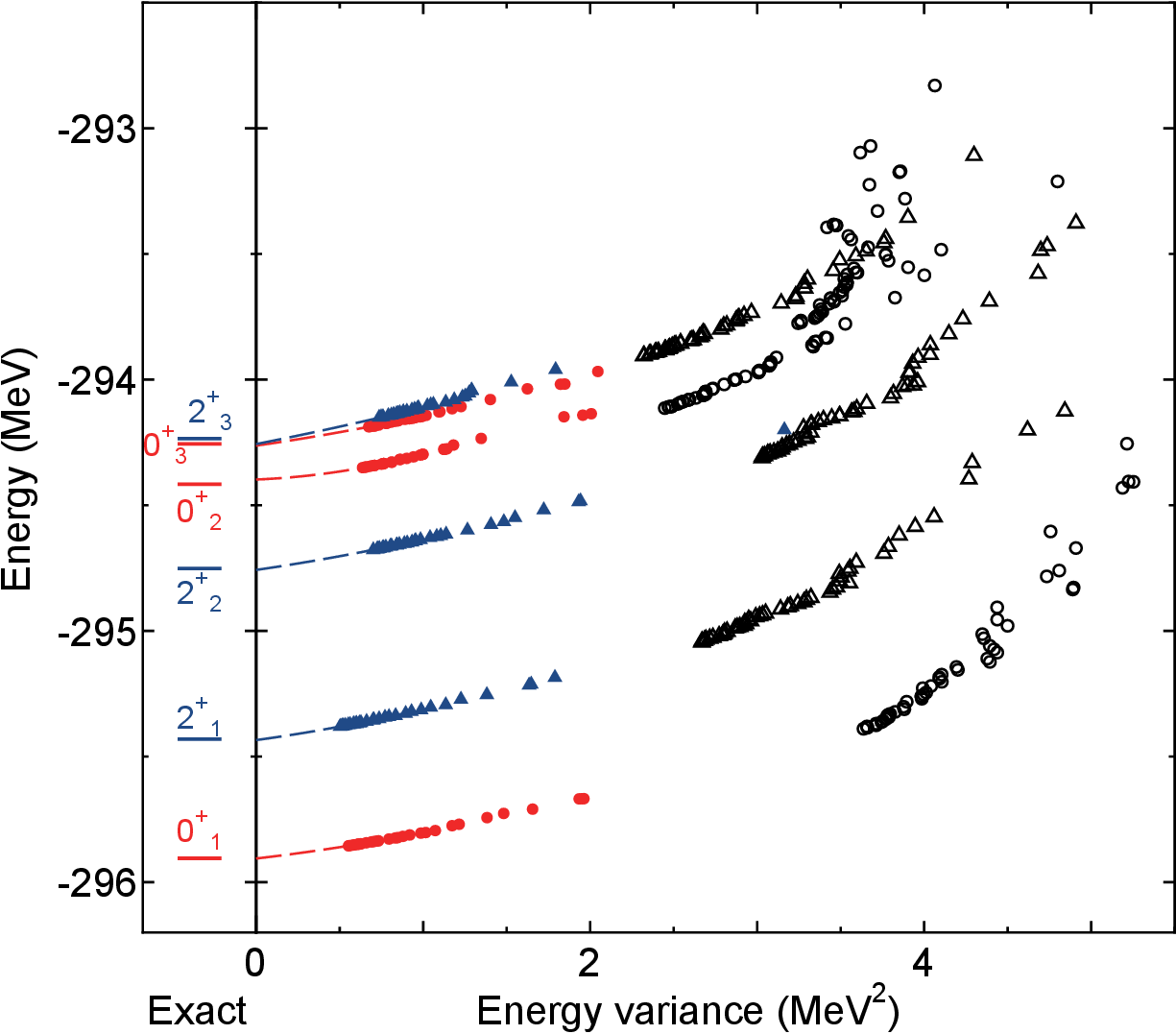}
    \caption{Energy-variance plot of $^{132}$Ba. 
    The red circles (blue triangles) show the energy and variance of the $0^+_1$, $0^+_2$, and $0^+_3$ ($2^+_1$, $2^+_2$, and $2^+_3$) states provided by the QVSM. 
    Left panel shows the exact shell-model energies.
    The black open circles and triangles are those obtained by the MCSM.
    Taken from Ref.~\cite{QVSM2021_PhysRevC.103.014312}.
    }
    \label{fig:eve-qvsm}
\end{figure}

The energy-variance extrapolation has also been applied to the QVSM framework in a similar way to the MCSM. 
Efficient computation of the QVSM energy variance  is more complicated than for the MCSM  and discussed in Ref.~\cite{QVSM2021_PhysRevC.103.014312}.
As an example of the QVSM extrapolation,  Fig.~\ref{fig:eve-qvsm} plots the QVSM energy variance.
The QVSM yields smaller energy variances than the MCSM, allowing a more reliable  extrapolation. The extrapolated energies agree precisely with the exact shell-model results.

Utilizing the QVSM, the shape phase transition of the Nd and Sm isotopes \cite{tsunoda2023shape} and the shape coexistence of $^{100}$Zr \cite{shimizu2022mdpi} have been investigated.
In the evaluation of neutrinoless double-beta-decay nuclear matrix elements (NMEs) in particular, the MCSM shows too slow convergence as a function of the number of basis states because the NMEs are quite sensitive to the pairing correlation, requiring a large number of   Slater-determinant basis states. 
The QVSM calculation reaches convergence within a small number of basis states since the quasi-particle-vacua basis states efficiently captures pairing correlation~\cite{QVSM2021_PhysRevC.103.014312,tsunoda2023shape}.
The projected GCM with shell-model Hamiltonians has also been applied to the NMEs \cite{Jiao2017,Jiao2018}, where the proton-neutron pairing amplitudes are taken as generator coordinates in addition to the quadrupole deformation.
More recently, the prevailing triaxial shapes of rare-earth nuclei including $^{166}$Er and $^{154}$Sm \cite{Otsuka2025Triaxial} and the emergence of the $\gamma$-vibrational states  \cite{tsunoda2025vibrational} have been investigated employing the $T$-plot analysis of the QVSM wave functions.

\subsection{Summary and perspectives}

In the MCSM and QVSM,  shell-model wave functions are approximated as a linear combination of  angular-momentum- and parity-projected many-body basis states, variationally optimized  to minimize the energy. 
While the MCSM employs = Slater determinants, the QVSM uses  number-projected quasi-particle vacua,  enabling the efficient  treatment of pairing correlations. Since  number projection makes the computation of the matrix elements one order of magnitude heavier, the QVSM provides an advantage mainly for medium-heavy and heavy nuclei where  pairing correlations play an important role. 
Computing the energy variance measures how well a wave function approximates
an eigenstate, allowing us to extrapolate accurately to the exact energy.
Analysis using $T$-plot enables visualization of the intrinsic shape and its fluctuation.

In the near future, the QVSM will be extended by including proton-neutron-pairing, important for $N\approx Z$ nuclei. This extension will improve the description of  isoscalar pairing, to which the neutrinoless double-beta decay nuclear matrix element is sensitive \cite{Jiao2018,menendez2016testing}.
The MCSM code has been ported to GPUs, which extends its applicability, for example to the no-core MCSM using an $e_\textrm{max}=7$ model space.
Further \textit{ab initio} studies combined with the VS-IMSRG method are anticipated \cite{kumar2026probing}.


\section{The
     discrete non-orthogonal basis shell model}

\label{sec:DNO}

The Discrete Non-Orthogonal Shell Model (DNO-SM) shares with the Monte Carlo Shell Model a basis of 
projected Slater determinants that efficiently capture collectivity. 
Yet the 
conceptualization of both methods, and the resulting recipes  for generating 
candidate reference states,  differs in important aspects. In particular, 
the MCSM was inspired by a path-integral formulation of the shell model, 
while, as we will soon see, the DNO-SM arose from embedding generator coordinate methods in a shell-model framework.

\subsection{Motivation}

The Discrete Non-Orthogonal Shell Model  was initially developed~\cite{DNO2022_PhysRevC.105.054314} to address the selection of non-orthogonal Slater determinants within the variational domain defined by triaxial quadrupole and cranking degrees of freedom, building upon the Caurier minimization technique~\cite{Caurier1975note}. Within these specific degrees of freedom, the Caurier technique determines the minimal configuration set required to achieve numerical convergence.

However, the systematic discrepancies between these variational results and the exact shell-model diagonalizations, particularly in ground-state binding energies, drove a formal examination  of operating with non-orthogonal Slater determinants~\cite{DNO2022_PhysRevC.105.054314}. The physical origin of these deviations in binding energies has been the subject of prior investigations~\cite{Horoi2009_PhysRevC.79.014311,MCSM2012,Gao2018_PhysRevC.98.021301,Bally2019PF_PhysRevC.100.044308} within both Projection After Variation (PAV)~\cite{honma_1996_qmcd2,otsuka_2001_ppnp,Horoi2009_PhysRevC.80.034325,Horoi2009_PhysRevC.79.014311,Bally2019SD_PhysRevC.104.054306,Bally2019PF_PhysRevC.100.044308,DNO2022_PhysRevC.105.054314} and Variation After Projection (VAP)~\cite{Hjelt2002vampir,Schmid2004,MCSM2012,Gao2018_PhysRevC.98.021301,QVSM2021_PhysRevC.103.014312} frameworks. Crucially, these challenges raised the question of whether exact shell-model diagonalization solutions could be systematically recovered through variational approaches in realistic nuclear structure calculations. 

Recent advancements within the DNO-SM framework~\cite{DNO2026vapSlater} have demonstrated that discrete non-orthogonal Slater determinants can reproduce to high accuracy shell-model solutions in both VAP and PAV schemes, provided that the trial PAV reference wave functions incorporate relevant many-particle many-hole configurations superimposed on the triaxially deformed states. As discussed below, the physical origin of these many-particle many-hole excitations is connected to the presence of pairing correlations,  captured by non-orthogonal Slater determinants optimized via the VAP approach. These findings motivate a vision of the nuclear shell model in terms of non-orthogonal representations. This theoretical motivation is structured around a three-step program:

\begin{itemize}

\item Step 1: Establishing a  mathematical foundation for discrete non-orthogonal bases for the Hill-Wheeler equation used in generator-coordinate methods;

\item Step 2: Demonstrating the practical resolution of full-fledged shell-model wave functions utilizing a discrete non-orthogonal Slater determinant basis, whenever full space diagonalization results are available as benchmarks;

\item Step 3: Understanding the  physical meaning of the non-orthogonal configurations employed to construct correlated nuclear states.

\end{itemize}

The initial step was formally established in~\cite{Deumens1979} but long remained underutilized as a side-note theorem. Until recent formulations of the Discrete Non-Orthogonal Shell Model, it received limited attention, serving primarily as a formal justification for discretization in the continuous Generator Coordinate Method (GCM). The second step has recently been executed with robust results in various applications~\cite{Gade2025NatPhys,DNO2026vapSlater,Ha2025NatCom,Bentley2026prl}. The final step remains the subject for near-future studies.

\subsection{Framework}

\subsubsection{Origin story for non-orthogonal representations: The Broeckhove-Deumens-Wuyts theorem}

The story of the DNO-SM  begins with
the resolution of the long-standing debate concerning the mathematical nature of the weight functions within the original integral Hill-Wheeler-Griffin representation of the GCM~\cite{Hill1953_PhysRev.89.1102,Griffin1957_PhysRev.108.311,Peierls1957,Yoccoz1957A_Moments_Inertia,PEIERLS1962}:
\begin{equation}
\psi = \int d\alpha f(\alpha) \phi(\alpha). 
\label{GCM_ansatz}
\end{equation}
In the continuous formulation of Eq.~\eqref{GCM_ansatz}, the weight functions $f(\alpha)$ do not necessarily converge to square-integrable functions and can exhibit singular distributions~\cite{Wong1970gcm,Giraud1972gcm,Lathouwers1974gcm}. These analytical features were investigated extensively, and various remedial methodologies  proposed~\cite{Giraud1973gcm_PhysRevLett.31.399,Lathouwers1974gcm,Lathouwers1976gcm,Piza1977_PhysRevC.15.1477,Piza1978gcm,Piza1980_PhysRevC.21.425}. For instance, the explicit connection between the continuous representation and the existence of a collective subspace transforming the integral Hill-Wheeler-Griffin equation into a standard many-body Schrödinger equation via naturally orthonormal states was thoroughly examined in Refs.~\cite{Piza1977_PhysRevC.15.1477,Piza1978gcm}. In practical calculations, however, the replacement of the integral expansion, Eq.~\eqref{GCM_ansatz}, with the discrete expansion, 
\begin{equation}
\psi = \sum_{i=1}^{\infty} f(\alpha_i) \phi(\alpha_i).
\label{GCM_discrete}
\end{equation}
within a finite-dimensional scheme became a standard procedure~\cite{Wong1975gcm,Flocard1976gcm,Piza1977_PhysRevC.15.1477}. 
Simplified toy models provided quantified comparison between these two representations~\cite{Chatto1978gcm,Arickx1981gcm,Mohallem1985gcm,Mohallem1986gcm}. 
Caurier~\cite{Caurier1975note} proposed a practical answer to the question of selecting 
the numerical mesh points $\alpha_i$ in  Eq.~\eqref{GCM_discrete}. The rigorous formal proof that such a discretization is mathematically allowed came about through the Broeckhove-Deumens-Wuyts (BDW) theorem~\cite{Deumens1979}, which showed for a 
countable, dense vector space of square-integrable functions, e.g. $\phi(\alpha)$, 
for any closed subspace there exists a countable skew or non-orthogonal basis.

The BDW theorem  provides the mathematical justification for the discrete expansion, eliminating the necessity of relying on integral-approximating schemes and validating prior empirical choices~\cite{Wong1975gcm,Flocard1976gcm,Piza1977_PhysRevC.15.1477}. Giraud \textit{et al.}~\cite{Giraud1973gcm_PhysRevLett.31.399} had also devised a conceptually related discrete expansion for the resolution of quantum scattering problems.

From the practical side, as emphasized in Ref.~\cite{DNO2026vapSlater}, the primary challenge is
finding an 
efficacious implementation, for example pitting the  straightforward Projection After Variation  against 
the numerically more intensive Variation After Projection. The history of the nuclear shell model is 
full of such trade-offs, such as efforts to reduce basis dimensions via the incorporation of symmetry restoration, notably rotational and parity symmetries, when transitioning from spherical many-body Slater determinants in the $M$-scheme to the symmetry-adapted bases in the $J$-scheme. Although both schemes represent the exact same underlying Hamiltonian, the $M$-scheme offers greater algorithmic simplicity at the cost of combinatorially exploding dimensions, whereas the $J$-scheme reduces the matrix dimension for a given $J^\pi$ by encoding symmetry constraints directly into the basis states, but at a 
significant numerical cost per basis state and matrix element.
We address this point below in our application of the Caurier technique to the discrete expansion in Eq.~\eqref{GCM_discrete}. The empirical efficacy of using symmetry-preserving bases was similarly noted within the VAMPIR framework utilizing a Bogoliubov \textit{ansatz} under the VAP approach~\cite{Hjelt2002vampir}: 

\textit{``In principle the method converges to the exact result of the shell-model diagonalization if only enough correlating determinants are taken into account. In practice, it is in general not possible to achieve this ambitious goal since the numerical effort increases quadratically with the total number of correlating determinants. However, usually excellent results (sometimes even exact) can be obtained already by considering only a few configurations.''}

\subsubsection{The Caurier energy-minimization criterion and the variational projection framework}
To make the 
the discrete expansion in Eq.~\eqref{GCM_discrete} practical, one requires an algorithmic scheme to identify the dominant physical components of the  set $\{\phi(\alpha_i),i=1,2,...\}$. The iterative optimization protocol proposed by Caurier~\cite{Caurier1975note,Deumens1979,DNO2022_PhysRevC.105.054314,DNO2026vapSlater} in 1975 establishes a straightforward and systematic scheme based strictly on the energy minimization criterion: \textit{``the first point $\alpha_1$ is the one such that $\phi(\alpha_1)$ minimizes the energy. The second point $\alpha_2$ is chosen in such a way that the energy obtained from diagonalizing the Hamiltonian in the $2$-dimensional space spanned by $\phi(\alpha1)$ and $\phi(\alpha_2)$ be a minimum. One proceeds in the same way to determine the third basis vector $\phi(\alpha_3)$ etc..''}  

In nuclear structure calculations, this variational procedure efficiently finds the configurations necessary to describe physical phenomena such as ground- and excited-state triaxial deformations~\cite{Rocchini2023_PhysRevLett.130.122502,Gade2025NatPhys} within the $N=40$ island of inversion, shape coexistence and evolution~\cite{Nies2023_PhysRevLett.131.222503,Dudouet2024_PhysRevC.110.034304,Yaneva2024Pd,Gade2025NatPhys} and structural shape transitions~\cite{Lalanne2025,Ha2025NatCom,Bentley2026prl}. For instance, the characterization of deformation profiles in odd-mass systems~\cite{Dudouet2024_PhysRevC.110.034304,Lalanne2025}, specifically the shape parentage inherited by odd-even nuclei from their even-even cores, can be systematically mapped~\cite{Nies2023_PhysRevLett.131.222503}. Within this approach, the basis dimension required to capture the essential collective physics remains restricted. For even-even systems, approximately a dozen intrinsic configurations 
are sufficient to resolve the collective quadrupole degrees of freedom and their associated mixing~\cite{Rocchini2023_PhysRevLett.130.122502}, whereas odd-$A$ nuclei typically necessitate an expanded set of configurations~\cite{Dudouet2024_PhysRevC.110.034304}.

Because we use  Slater determinant configurations $\ket\Phi$ that break rotational symmetry, 
we  restore good angular momentum
through the application of the angular momentum projection operator $\mathcal P^J_{MK}$~\cite{RingSchuck1980}:
\begin{equation}
\mathcal P^J_{MK}\ket\Phi= \int d\Omega \: \mathcal D^{J*}_{MK} \hat R(\Omega) \ket{\Phi}.
\end{equation}
The numerical integration over the Euler angles $\Omega=(\alpha, \beta,\gamma)$ is executed employing analytical meshes derived in Ref.~\cite{DNO2022_PhysRevC.105.054314} for the angles $(\alpha,\gamma)$ and the Gauss-Legendre quadrature for the angle $\beta$. 
(These Euler angles should not be confused with the quadrupole shape parameters $(\beta, \gamma)$ which we will use.) Within the space of these projected states, we find approximate eigenstates
\begin{equation}
    \ket{\alpha JM} = \sum_K f^J_K \mathcal P^J_{MK}\ket\Phi,
\end{equation}
where the configurational mixing amplitudes $\{f^J_K\}$ are determined  by the Hill-Wheeler-Griffin generalized eigenvalue equation~\cite{RingSchuck1980}:
\begin{equation}
    \sum_{K'}\Big[\elmx{\Phi}{\hat H\mathcal P^J_{KK'}}{\Phi} - E^J_\alpha\elmx{\Phi}{\mathcal P^J_{KK'}}{\Phi} \Big] f^{J}_{K'} = 0.
\label{HWG}
\end{equation}
For a single intrinsic Slater determinant $\ket\Phi$ evaluated via the standard self-consistent Hartree-Fock (HF) method, the resolution of Eq.~\eqref{HWG} corresponds to the Projected Hartree-Fock (PHF) approximation~\cite{Lauber2021}, which provides an adequate description of static nuclear deformation. 

In what follows we carry out constrained variational calculations, that is, 
we add to the Hamiltonian Lagrange multipliers times relevant operators, e.g.,
\begin{equation}
    \hat{H} \rightarrow \hat{H} + \sum_\mu \lambda_\mu \hat{Q}_{2\mu} + \omega \hat{J}_z 
    + \ldots
\end{equation}
where $\hat{Q}_{2\mu}$ is the usual quadrupole operator.
The Langrange multipliers $\lambda_\mu$, $\omega$, etc., are scanned to explore 
the $(\beta,\gamma)$ plane of deformation and angular momentum cranking. One could 
also add more constraints to explore for example octupole and hexadecupole deformation, 
but that increases the numerical burden, as discussed  in Sec.~\ref{sec:nobelium}. The most important deformations are 
selected via the Caurier minimization criterion. 
To simplify our notation, 
we suppress the constraining Lagrange multipliers, but it should be understood as being used.

To extend the framework beyond the single-configuration PHF limit, the energy functional $E[\Phi]$ must be variationally optimized in the explicit presence of the symmetry projection operators:
\begin{equation}
    E[\Phi] = \frac{\elmx{\alpha JM}{\hat H}{\alpha JM}}{\overlap{\alpha JM}{\alpha JM}}.
\end{equation}
The variational degrees of freedom can be parameterized by applying Thouless' theorem to the Slater determinants, where the anti-Hermitian matrix $Z$ generates a unitary transformation over the single-particle space:
\begin{equation}
  \begin{aligned}
    \ket{\Phi} = \mathcal N_0 e^{\sum_{ij}Z_{ij}a^\dagger_ia_j}\ket{\Phi_0}.
  \end{aligned}
  \label{Thouless}
\end{equation}
Here $\mathcal N_0$ is a normalization constant and $\ket{\Phi_0}$ denotes the unrotated reference state.  Varying the functional with respect to the matrix elements $Z^*_{ij}$ yields the multi-configuration Brillouin stability condition for the energy gradient:
\begin{equation}
\frac{\partial E}{\partial Z^*_{ij}} = \sum_{K,K'} f^{J*}_K f^J_{K'}
\int d\Omega \: \mathcal D^{J*}_{KK'}(\Omega) \elmx{\Phi}{\hat R(\Omega)}{\Phi} \:
\frac{\elmx{\Phi}{a^\dagger_j a_i\big(\hat H - E^J_\alpha\big)\hat R(\Omega)}{\Phi}}{\elmx{\Phi}{\hat R(\Omega)}{\Phi}} = 0, \:\: \forall i,j.
\label{Brioullin}
\end{equation}
The coupled variational equations, Eq.~\eqref{HWG} and~\eqref{Brioullin}, completely determine both the configurational mixing amplitudes $\{f^J_K\}$ and the optimal intrinsic state $\ket{\Phi}$ from an initial solution. Numerically, a preliminary set of amplitudes $\{f^J_K\}$ are obtained from diagonalizing Eq.~\eqref{HWG} using the initial configuration $\ket{\Phi_0}$, which subsequently enables the evaluation of the energy gradient $\partial E/\partial Z^*_{ij}$ in Eq.~\eqref{Brioullin}. 

Eq.~\eqref{Brioullin} relies on evaluating the transition matrix elements involving the rotation operator $\hat R(\Omega)$. Utilizing Wick's theorem~\cite{RingSchuck1980}, the generalized gradient expression can be cast into a compact matrix formulation: 
\begin{equation}
\begin{aligned}
\frac{\elmx{\Phi}{a^\dagger_j a_i\big(\hat H - E^J_\alpha\big)}{\Phi}}{\overlap{\Phi}{\Phi}} &=
\Big[D^T\big\{\mathrm{Tr}((t + \frac 1 2 \Gamma)\rho) - E^J_\alpha + (1-\rho)(t + \Gamma)\big\}\rho D^* \Big]_{ij}, 
\end{aligned}
\label{Grad}
\end{equation}
where $D$ represents the single-particle transformation matrix defining the occupied orbitals of the Slater determinant $\ket\Phi$. For an arbitrary pair of intrinsic states $\ket\Phi$ and $\ket{\Phi'}$, the norm overlap and the associated transition one-body density matrix $\rho$ and self-consistent fields $\Gamma$ are given by: 
\begin{align}
\overlap{\Phi}{\Phi'} = \mathrm{det}(D^\dagger D'), \:
\rho = D'(D^\dagger D')^{-1} D^\dagger, \:
\Gamma_{ik} = \sum_{jl} V_{ijkl}\rho_{lj}.
\end{align}
Based on the resulting energy gradient, the updated Thouless matrix is constructed iteratively via $Z^{(1)} = Z^{(0)} + \eta \frac{\partial E}{\partial Z^*}$, where $\eta$ denotes a flow parameter. The intrinsic state $\ket\Phi$ is subsequently evolved according to Eq.~\eqref{Thouless} and inserted into the Hill-Wheeler-Griffin equation, Eq.~\eqref{HWG}, for the next iteration. More sophisticated updating formula can be also constructed using powerful gradient-based algorithms available, such as conjugate-gradient and quasi-Newton methods~\cite{Nocedal2006};  we use the quasi-Newton method~\cite{Neff2008,Liu1989}. The flow parameter $\eta$ is chosen with a backtracking line search~\cite{Liu1989,Armijo1966grad}: one starts with a typically "large" $\eta\approx 1.0$ and then reduce $\eta$ until the descent condition is satisfied~\cite{Liu1989}. We note that while the Lagrange-multiplier method is used to generate the constrained Hartree-Fock candidate states (for instance in the $(\beta,\gamma)$ plane) which are later subjected to the Caurier selection technique within the PAV scheme, the VAP minimization itself is performed freely without any constraints.

The next and important step is to systematically incorporate the configurations driven by pairing correlations. In the PAV scheme built upon deformed Hartree-Fock states, the central mechanism relies on time-reversal invariance. The construction of time-reversed many-particle many-hole $\ket{\Phi^{NpNh}}$ on top of a time-reversal invariant, deformed Slater determinant $\ket\Phi$ at a given deformation $(\beta,\gamma)$ proceeds as follows. One defines a neutron excitation number $m_n = 0,1,2,...$ and a proton excitation number $m_p=0,1,2,...$ such that the total particle-hole excitation order $N=m_n+m_p$ is fixed. Then, for each even excitation order $N=0,2,4,6,8,...$, the set of configurations $\ket{\Phi^{NpNh}}$ is generated under the constraint $\elmx{\Phi^{NpNh}}{\hat J_z}{\Phi^{NpNh}} < \epsilon$, where $\epsilon$ represents a numerical tolerance of order $ 10^{-7}$. The ensemble of non-orthogonal states generated via this procedure forms a complete basis for the ground state, as cross-referenced in Table~\ref{Exactsd}~\cite{DNO2026vapSlater}. This complete non-orthogonal representation is designated as $\it\Gamma^{(PAV)}_0$.

On the other hand, within the VAP framework where no external constrained are imposed beforehand, the final stage orchestrates  optimizing the collective ensemble of Slater determinants $\{\ket{\Phi_q}\}$. Note that here all correlations beyond the Hartree-Fock level, including pairing correlations, are automatically incorporated through the configuration mixing governed by the dynamics of the system itself. As illustrated in Ref.~\cite{DNO2026vapSlater}, two extreme cases exist:
\begin{itemize}
    \item The simultaneous variational optimization of all intrinsic states within the ensemble, known as the Resonating Hartree-Fock (Res-HF) framework~\cite{Fukutome1988} in quantum chemistry;

    \item The sequential optimization of one intrinsic state at a time, designated as the few-determinant (FED) approach~\cite{Schmid1989}, which adapts the Caurier energy-minimization philosophy directly into the VAP framework;
\end{itemize}

The DNO-SM framework combines these two approaches into a hybrid scheme: starting from an ensemble of $q_0$ previously optimized Slater states, a simultaneous Res-HF otpimization is executed over a set of $q$ newly introduced configurations. The final ensemble of varitaionally optimized non-orthogonal Slater determinants obtained via this hybrid approach is designated as $\it\Gamma^{(VAP)}_0$.

Table~\ref{Exactsd} provides a direct comparison between the PAV and VAP schemes employing non-orthogonal Slater determinants and full-fledged shell-model diagonalizations. The numerical results establish that:
\begin{itemize}
\item[i)] The explicit incorporation of many-particle many-hole excitations ($NpNh$) on top of the most relevant triaxially deformed configurations, as identified by the Caurier minimization procedure, is responsible for recovering the missing ground-state correlation energies in prior studies~\cite{Horoi2009_PhysRevC.79.014311,Horoi2009_PhysRevC.80.034325,DNO2022_PhysRevC.105.054314,Gao2018_PhysRevC.98.021301,Bally2019SD_PhysRevC.104.054306};

\item[ii)] For ground-state correlations, the Caurier minimization approach shows that the required $NpNh$ configurations are composed of time-reversed intrinsic partners coupled to $K=\langle \hat J_z\rangle=0$, identifying pairing excitations as the essential physical component. In other words, they consist of pair excitations alone;

\item[iii)] The highly expanded basis of triaxial-based configurations required in the PAV framework is numerically verified to be equivalent to a significantly smaller set of optimized non-orthogonal Slater determinants via the VAP approach. Both methods converge  to the same shell-model diagonalization limits. 
\end{itemize}

\begin{table}[tbh]
\centering
\caption{Comparison of ground-state binding energies of light $s$-$d$ $N=Z$ nuclei using the USDB effective interaction. Calculations are performed under different approaches:  the PAV approach employing the Caurier minimization method to generate the set of non-orthogonal states $\it\Gamma_0^{(PAV)}$, within the sextant of deformation parameters $(\beta,\gamma)$
defined by $0^\circ \leq \gamma \leq 60^\circ$ (second column), and with the further inclusion of $NpNh$ time-reserved pair excitations (third column), the VAP approach generating the corresponding set of non-orthogonal states $\it\Gamma_0^{(VAP)}$ (fourth column), and the shell-model diagonalization in the full valence space $\mathscr H_{SM}$. Numerical results are taken from Ref.~\cite{DNO2026vapSlater}. For each nucleus, the first line reports the binding energy in MeV; the second line indicates the number of optimized configurations utilized in the respective calculation.\label{Exactsd}}
\scalebox{0.95}{
        \begin{tabular}{ccccc}
          \hline\hline 
          & \multicolumn{2}{c}{$\it\Gamma_0^{(PAV)}$} & \multirow{2}{*}{\textcolor{black}{$\it\Gamma_0^{(VAP)}$}} & \multirow{2}{*}{$\mathscr H_{SM}$} \\ \cline{2-3}
          & $(\beta,\gamma)$ & $(\beta,\gamma)$+$NpNh$ & \\ 
          \hline
          \multirow{2}{*}{$^{20}$Ne} & $-40.35736$  & $-40.47233$  &  $-40.47231$     &$-40.47233$ \\
                                    & $7$ & $51$ & $3$   &  $640$ \\
          \multirow{2}{*}{$^{24}$Mg} & $-86.73278$  & $-87.10428$  & $-87.10405$     & $-87.10445$ \\
                                    & $16$ & $975$ & $16$   &  $28503$ \\
          \multirow{2}{*}{$^{28}$Si} & $-135.21742$ & $-135.85891$ &  $-135.86003$     & $-135.86073$ \\
                                    & $28$ & $4255$ & $45$   &  $93710$ \\
          \multirow{2}{*}{$^{26}$Al} &   &   & $-105.74901$  & $-105.74934$ \\
                                    &   &   & $24$   &  $26914$ \\
          \hline\hline
      \end{tabular}}
\end{table}
These  benchmarks demonstrate the efficacy of using a deterministic, non-orthogonal basis for
realistic shell-model Hamiltonians, where the simultaneous interplay between collective deformation and superfluid pairing correlations has historically been difficult to isolate completely~\cite{Horoi2009_PhysRevC.80.034325,Horoi2009_PhysRevC.79.014311,Bally2019SD_PhysRevC.104.054306,DNO2022_PhysRevC.105.054314,Hjelt2002vampir,Gao2018_PhysRevC.98.021301}. 
In particular, we use the VAP framework to efficiently capture collective deformation properties, with additional  correlations arising from many-particle many-hole ($NpNh$) degrees of freedom that lie beyond the constraints of standard collective  coordinate spaces.

\subsection{Description of pairing correlations in non-orthogonal Slater determinantal representation}

Within the shell-model framework, the dominant components of effective nuclear interactions are governed by Elliot's quadrupole-quadrupole force, higher-order multipole fields, and the pairing interaction~\cite{Zuker1996_PhysRevC.54.1641,Nowacki2021_PPNP}. The pairing component traditionally introduces significant difficulties within both the standard Projected Hartree-Fock approximation~\cite{Lauber2021} and the conventional GCM frameworks (see Ref.~\cite{DNO2026vapSlater} and references therein). 

To illustrate the numerical performance of non-orthogonal Slater determinantal representations under realistic nuclear shell-model interactions, and in particular the pairing component, we first examine the $^{62}$Cr nucleus, positioned at the center of the $N=40$ neutron-rich island of inversion. For this nucleus, full-space shell-model diagonalization is computationally tractable within the full $pf$ valence space for protons and an extended $pf+g_{9/2}+d_{5/2}$ space for neutrons, using the LNPS effective interaction~\cite{Lenzi2010_PhysRevC.82.054301}. Recent experimental observation of shape coexistence~\cite{Gade2025NatPhys} confirm the high accuracy of the LNPS interaction in reproducing collective rotational band structures and electromagnetic $E2$ transition probabilities within this mass region. The ground-state of $^{62}$Cr is characterized by a significant structural mixing between $2p2h$ and $4p4h$ intruder neutron excitations across the $N=40$ shell gap~\cite{Lalanne2025}. 

Table~\ref{Cr62} provides a systematic comparison of calculated observables, including absolute shell-model ground-state energies $E(0^+_{gs})$, excitation energies of the $2^+_1$ state, reduced transition probabilities $B(E2;2^+_1\to 0^+_{\rm gs})$, and the corresponding subshell occupations $n_{g9/2},n_{d5/2}$ 
for the neutron intruder $g_{9/2}$ and $d_{5/2}$ orbitals. These indicators illustrate how pairing correlations structurally modify the correlated many-body wave function. At the single-configuration Projected Hartree-Fock level, the solution converges to a rigid $4p4h$ intruder structure, characterized by a complete localized particle-excitation across the shell gap ($n_{g9/2}+n_{d5/2} = 4.00$). This localization forces an artificially enhanced rotational profile relative to the full configuration-interaction limit $(\mathscr H_{SM})$, where the rigid intruder configuration is dynamically smeared via configuration mixing with the $2p2h$ components~\cite{Lalanne2025}. Consequently, the PHF state underestimates the $2^+_1$ excitation energy and overestimates the $B(E2)$ value, a systematic feature of the single-determinant projection restriction. 

Crucially, full diagonalization in the collective triaxial coordinate space $\mathcal E_{def}(\beta,\gamma)$,
found by Lagrange-parameter constrained variation and
defined within the standard sextant $(0^\circ \leq \gamma \leq 60^\circ)$, captures only a limited fraction of the missing correlation energy. The Caurier energy-minimization procedure drastically compresses the required basis dimension of $\mathcal E_{def}(\beta,\gamma)$ by a factor of approximately $8$, while preserving identical numerical solutions. This benchmark demonstrates that merely expanding the number of deformed configurations within the collective $(\beta,\gamma)$ plane is  insufficient to modify the rigid $4p4h$ intruder structure and quench the collective $E2$ transition. 

In contrast, the  introduction of time-reversed partner $2p2h$ configurations  on top of each fixed $(\beta,\gamma)$ orientation yields a significant shift in the absolute ground-state binding energy. The reduction in the $g_{9/2}$ and $d_{5/2}$ orbital occupations reflects a structural rearrangement driven by pairing-induced configuration mixing, accurately 
reproducing the full configuration-interaction value.  

\begin{table}[tbh]
\centering
      \caption{Influence of ground-state pairing correlations on the $2^+_1$ excitation energy, reduced $E2$ transition probability, and neutron orbital occupations ($n_{g9/2}$ and $n_{d5/2}$) in $^{62}$Cr using the LNPS interaction. Experimental data (EXP) are taken from Ref.~\cite{Gade2025NatPhys}. Calculations are performed under different approaches: the Projected Hartree-Fock (PHF), the full PAV diagonalization in the collective triaxial space $\mathcal E_{def}(\beta,\gamma)$ defined by the standard sextant $0^\circ \leq \gamma \leq 60^\circ$, the PAV approach under the guidance of the Caurier minimization method to generate the set of non-orthogonal states $\it\Gamma_0^{(PAV)}$, within the $(\beta,\gamma)$ sextant alone and with the further inclusion of $2p2h$ time-reserved pair excitations, the VAP approach generating the corresponding set of non-orthogonal states $\it\Gamma_0^{(VAP)}$, and the shell-model diagonalization in the full valence space $\mathscr H_{SM}$.}
      \label{Cr62}
      \begin{tabular}{ccccccccc}
          \hline\hline
          \multirow{2}{*}{$^{62}$Cr}  & \multirow{2}{*}{PHF} & \multirow{2}{*}{$\mathcal E_{def}(\beta,\gamma)$} && \multicolumn{2}{c}{$\it\Gamma_0^{(PAV)}$} & \multirow{2}{*}{$\it\Gamma_0^{(VAP)}$} & \multirow{2}{*}{$\mathscr H_{SM}$} & \multirow{2}{*}{EXP} \\\cline{5-6}
                &  &   && $(\beta,\gamma)$ & $(\beta,\gamma)+2p2h$~\cite{Gade2025NatPhys} &  &   & \\
          \hline
          Dimensions & $1$ & $351$ && $44$ & $711$ & $94$  & $1.1\times 10^9$  &  \\
          $E(0^+_{gs})$ (MeV) & $-211.912$ & $-212.478$ && $-212.426$ & $-213.386$ & $-214.138$ & $-214.138$ & \\
          $E^*(2^+_1)$ (keV)  & $234$ & $302$  && $288$ & $437$ & $569$ & $544$ & $446$  \\ 
          $B(E2,2^+_1\to 0^+_{gs})$ (e$^2$fm$^4$) & $453$ & $453$ && $458$ & $403$ & $379$ & $362$ & $325(44)$ \\
          $n_{g9/2}$ & $3.25$ & $3.02$ && $3.03$ & $2.76$ & $2.70$ & $2.64$    \\
          $n_{d5/2}$ & $0.75$ & $0.74$ && $0.75$ & $0.59$ & $0.52$ & $0.51$   \\
          \hline\hline
      \end{tabular}      
\end{table}

\begin{figure}[htbp]
    \centering
    \includegraphics[scale=0.5]{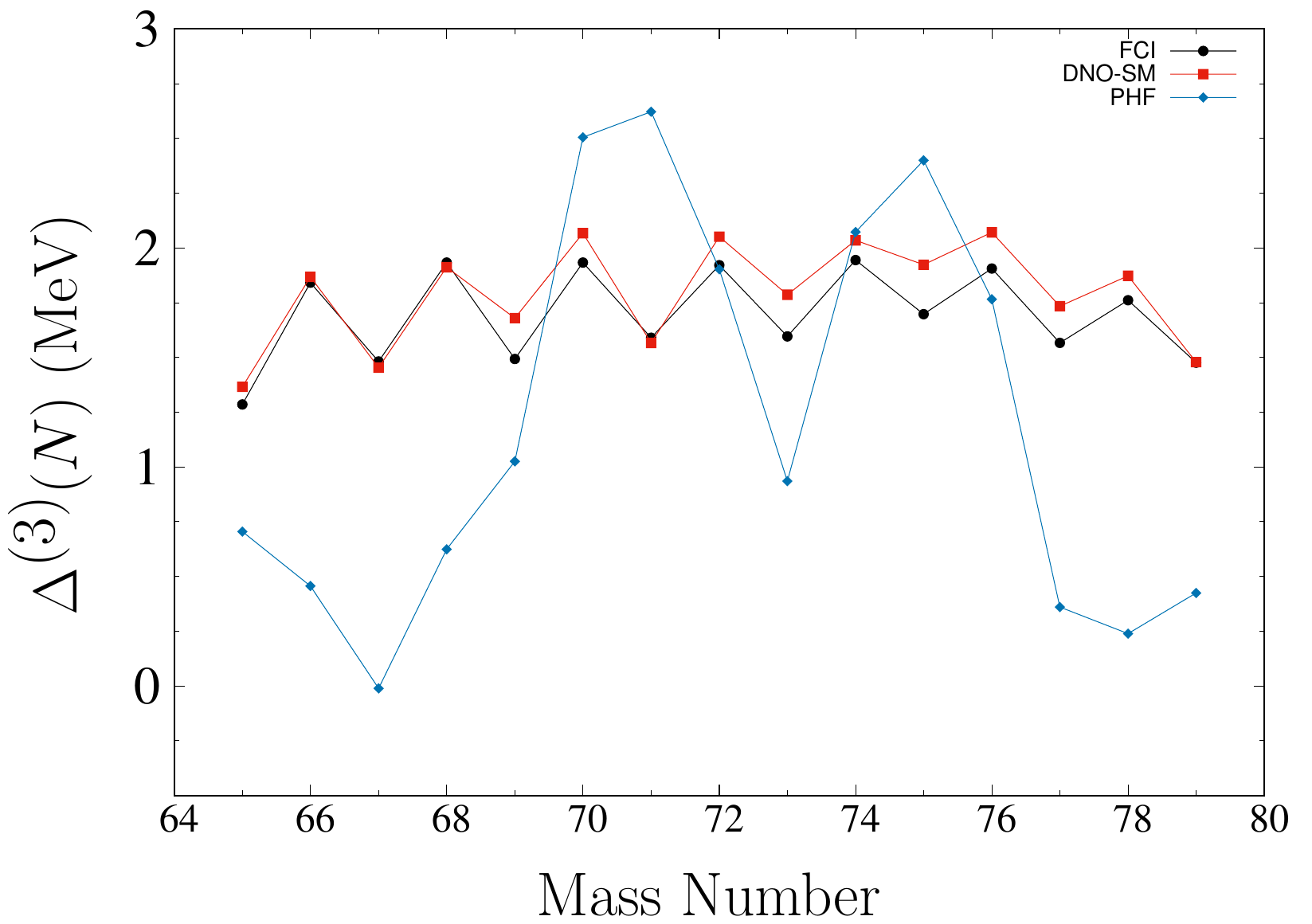}
    \caption{Odd-even mass staggering $\Delta^{(3)}(N)$ in Germanium isotopes evaluated via the Projected Hartree-Fock (PHF) method, DNO-SM calculations utilizing $20$ optimized VAP Slater determinants, and the full configuration-interaction (FCI) limits.}
    \label{DNO_OES}
\end{figure}

As a second illustrative example, we consider the odd-even mass staggering (OES), a measure of pairing correlations within mean-field frameworks~\cite{Bertsch2009_PhysRevC.79.034306,Satula1998_PhysRevLett.81.3599,Lauber2021}. The OES  is evaluated from the absolute ground-state binding energies $BE(N,Z)$ via the three-point difference formula:
\begin{equation}
    \Delta^{(3)}(N) = \frac{(-1)^N}{2} \Big[BE(Z,N+1) + BE(Z,N-1) - 2BE(Z,N)\Big].
\end{equation}
Prior  analyses~\cite{Lauber2021} emphasized the structural limitations of the single-configuration PHF approximation in reproducing the full-configuration OES. Following Ref.~\cite{Lauber2021}, Fig.~\ref{DNO_OES} presents the OES along the Germanium ($Z=32$) isotopic chain,  using the JUN45 effective interaction in the $f_{5/2}pg_{9/2}$ valence space~\cite{jun45}. 
The DNO-SM systematically improves OES over the PHF results which show important discrepancies with the full configuration-interaction along the whole isotopic chain. The correct OES behavior is recovered within the DNO-SM calculations utilizing an ensemble of $20$ VAP Slater determinants, confirming the mechanism identified in the $^{62}$Cr case study. 

In conjunction with the proofs detailed in Ref.~\cite{DNO2026vapSlater}, these realistic applications demonstrate the efficiency of the VAP Slater determinantal representation in capturing superfluid pairing correlations across distinct structural regimes. Historically, the theoretical treatment of nuclear pairing has been considered the domain of quasi-particle formalisms using the generalized Bogoliubov ansatz. The DNO-SM calculations present a practical  representation of pairing correlations alternative to the Bogoliubov quasi-particle trial state. Instead, it is governed by the self-consistent restoration of broken rotational symmetries prior to variation, which systematically establishes the multi-configuration mixing required to describe quantum states far from the the independent-particle mean-field limits.

At a more fundamental level, within the nuclear shell model, this microscopic dynamics is traced back directly to the intrinsic anatomy of the effective nuclear interaction, as iconically summarized by A.P. Zuker~\cite{Zuker1996_PhysRevC.54.1641,Nowacki2021_PPNP}: \textit{``Pairing plus Quadrupole propose, Monopole disposes.''} Complementary to this interaction-driven principle, the DNO-SM results suggest a parallel variational framework  for structure within shell-model valence spaces: \textit{``Quadrupole proposes, Pairing in fact disposes.''} These two interrelated statements reflect the  connection between the underlying interaction and the configuration mixing mechanisms. 
Simultaneously capturing deformation and pairing correlations has been a persistent challenge 
in previous variational many-body approaches~\cite{honma_1996_qmcd2,otsuka_2001_ppnp,Horoi2009_PhysRevC.79.014311,Horoi2009_PhysRevC.80.034325,Hjelt2002vampir,Schmid2004,MCSM2012,Gao2018_PhysRevC.98.021301,Bally2019PF_PhysRevC.100.044308,Bally2019SD_PhysRevC.104.054306,QVSM2021_PhysRevC.103.014312,DNO2022_PhysRevC.105.054314}. 
This is particularly important in
 understanding  exotic nuclei--particularly near the proton-drip line and within superheavy systems--where the dimensions of the shell-model Hilbert space become completely prohibitive for conventional Lanczos-based diagonalization. In the next section we review the applications of the Discrete Non-Orthogonal Shell Model across these pivotal mass regions, highlighting such interplay between deformation fields and pairing correlations in exotic nuclei.

\subsection{Recent breakthroughs}

\begin{figure}[htbp]
  \centering
  \includegraphics[scale=0.35]{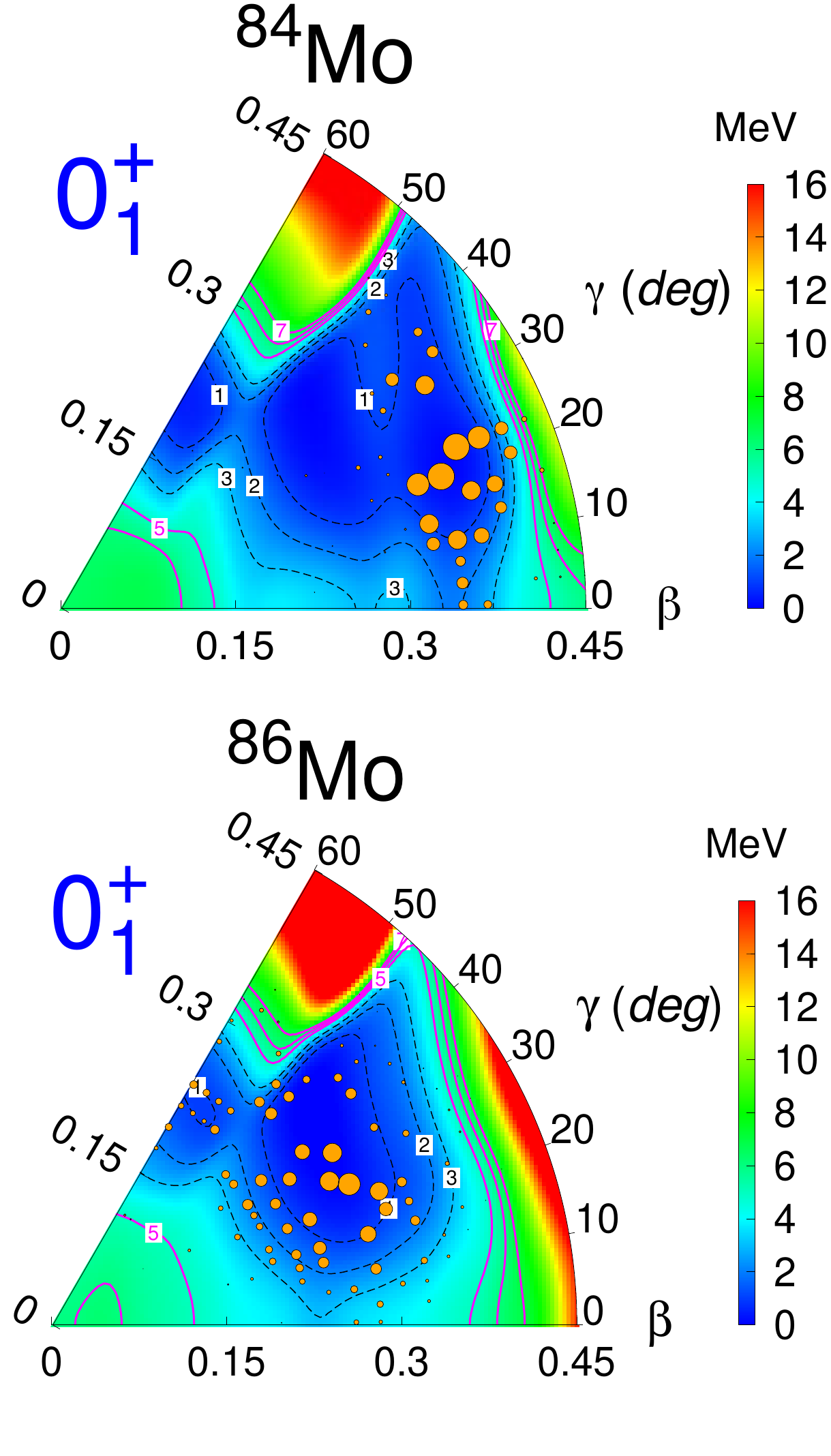}
  \caption{Ground-state wave functions of $^{84,86}$Mo defined within the triaxial $(\beta,\gamma)$ plane. Figure reproduced from Ref.~\cite{Ha2025NatCom}. \label{Molybdenum}}
\end{figure}

\subsubsection{Phase transitions in heavy $N=Z$ line nuclei: Collapse of nuclear collectivity}

Along the proton-rich $N=Z$ line, open-shell nuclei present a  computational challenge that pushes large-scale shell-model (LSSM) diagonalizations to their formal dimensional limits. The rapid evolution of nuclear collectivity from $^{64}$Ge, reaching its maximum in $^{80}$Zr~\cite{Llewellyn2020_PhysRevLett.124.152501} and systematically decreasing beyond it, requires the explicit inclusion of the full pseudo- and quasi-$SU(3)$ orbitals spanning across the $N=Z=40$ shell gap. This expanded space is essential to describe the competing deformed intruder configurations, but presents difficulties for traditional methods. 


Approaching the experimentally long-sought double magic $^{100}$Sn, $^{88}$Ru represents a pivotal case study. It is the heaviest $N=Z$ nuclide for which lifetime measurements of the $2^+_1$ state have been experimentally achieved. The multi-configuration mixing plays here an important role to interpret the observed collectivity and understand its structure. Comprehensive comparisons between LSSM and DNO-SM calculations show that energy convergence between the two methods is required to clarify the wave function structure, explaining the suppression of collectivity in $^{88}$Ru. This reduction in collective strength shares an identical physical origin with the structural transition observed in the $^{86}$Mo isotope, positioned two neutrons away from the deformed $^{84}$Mo. Indeed, a localized triaxially deformed $8p8h$ intruder structure governing the ground state of $^{84}$Mo is transformed into a complex multi-configuration of many-particle many-hole admixture that spans the entire potential energy landscape in $^{86}$Mo, as illustrated in Fig.~\ref{Molybdenum}~\cite{Ha2025NatCom}. 

We discuss now how these micro-structural transitions are clarified under the light of the Caurier basis selection method. As demonstrated in the $^{62}$Cr case study and in Ref.~\cite{DNO2026vapSlater}, the collective triaxial space $\mathcal E_{def}(\beta,\gamma)$ principally identifies the deformation properties, whereas the full pairing correlation space extends into the complementary single-particle degrees of freedom. For a strongly deformed nuclear system, the Caurier energy-minimization iterative procedure terminates within a restricted basis dimension due to its variational nature. Conversely, when pairing correlations dominate over the localized deformation fields, the energy-minimization procedure, operating strictly within the deformation space $\mathcal E_{def}(\beta,\gamma)$, compensates for the absent pairing degrees of freedom by generating a complex fragmentation. The resulting correlated wave function is thus distributed across multiple deformed many-particle many-hole configurations over the potential energy surface, as observed in $^{86}$Mo~\cite{Ha2025NatCom} and $^{88}$Ru~\cite{Bentley2026prl}. 

The Caurier energy-minimization criteria thus provides a formal diagnostic tool to isolate and evaluate the relative importance of pairing correlations versus static geometric deformation, even when the variational space is initially restricted to the collective $\mathcal E_{def}(\beta,\gamma)$ coordinates. As established in Ref.~\cite{Bentley2026prl}, the VAP method utilizing non-orthogonal Slater determinants fully incorporates this pairing complement and recovering the full shell-model space solutions.

\begin{figure}[htbp]
  \centering
  \includegraphics[scale=0.38]{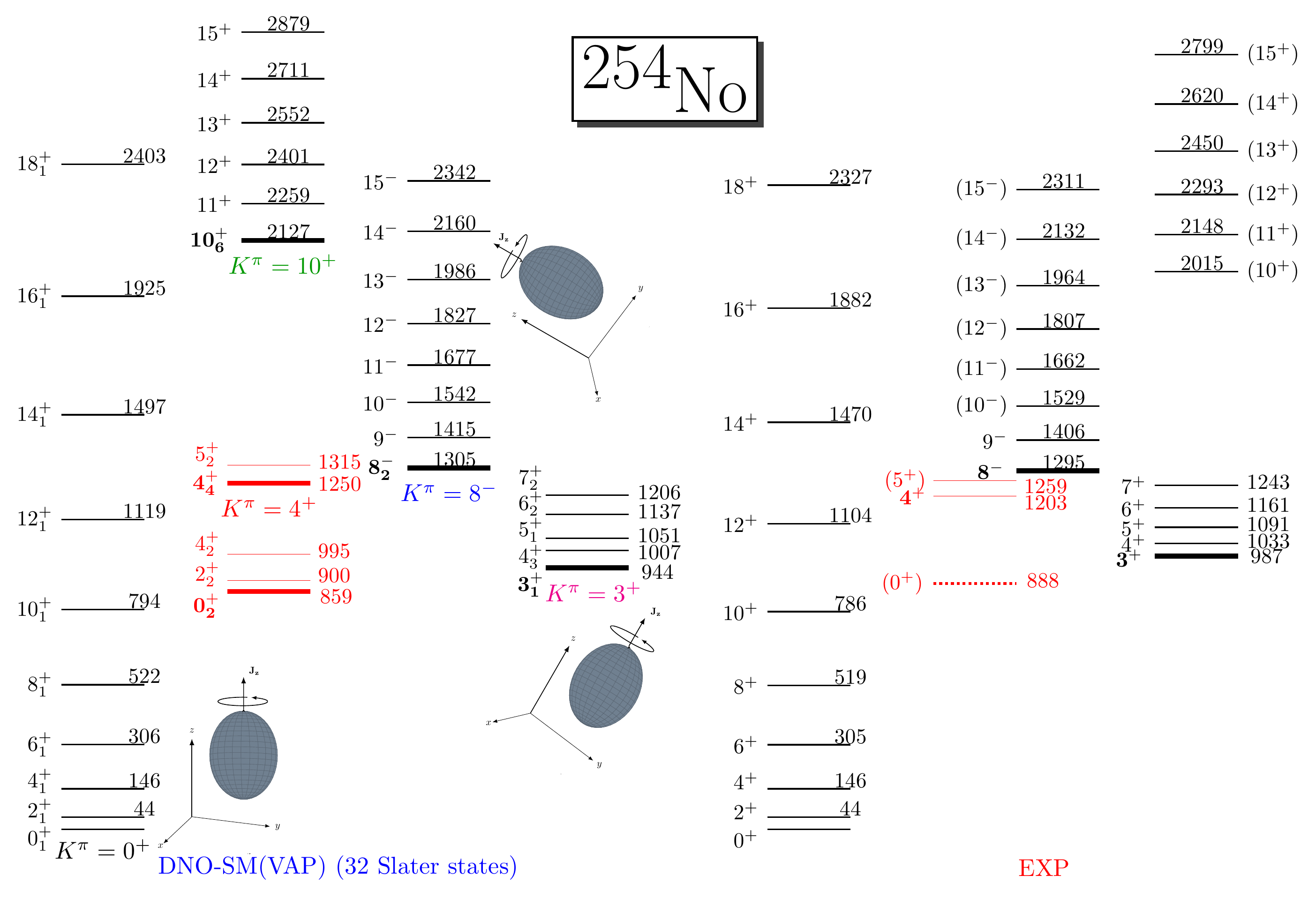}
  \caption{Comparison between theory and experiments for $^{254}$No. Red levels are the newly proposed states in Refs.~\cite{ForgePhD2023,Forge2026}. The $K$-band heads (bold lines) whose associated $K$ components amount up to $\sim 95\%$, probe the axial symmetry preservation in the correlated wavefunction. The ellipsoids, with different orientations (pointing to the appearance of different $K$ bands), thus illustrate the analogy to a classic rotating axial rigid rotor (cf. pages 475-476~\cite{RingSchuck1980}). Figure reproduced from Ref.~\cite{Dao2026No254}. \label{254No}}
\end{figure}

\subsubsection{Crossing the boundary: a first shell-model spectroscopy description of superheavy nuclei}

\label{sec:nobelium}

The development of the discrete nonorthogonal shell model has enabled, for the first time, the systematic study of deformed transactinide nuclei within the shell model framework~\cite{DNO2022_PhysRevC.105.054314,DNO2026vapSlater,Dao2026No254,Dao2025ischia}. These superheavy systems, loosely defined with the number proton $Z\geq 102$, are obviously far beyond the current diagonalisation capacities of actual shell-model codes.  The DNO approach enabled the first  shell-model calculations of the superheavy nucleus $^{254}$No~\cite{DNO2022_PhysRevC.105.054314}. The ground-state rotational band and the isomeric states $8^- (K=8)$ were described on an equal footing, pointing to a promising avenue to study such a superheavy system. The result, in particular regarding the short-lived isomer $3^+ (K=3)$ state energy location, also indicated either a further refinement of the Kuo-Herling-based effective interaction, which was not constrained to the region around $^{254}$No, or a better understanding of the PAV approach with triaxial $(\beta,\gamma)$ configuration mixing is needed. Note that, in the PAV approach, adopting more multipole deformations or pairing constraints in the spirit of the traditional GCM are technically possible but computationally expensive. The dimensionality is of order $10^d$ where $d$ is the number of generator coordinates. A recent study in Nobelium isotopes and neighboring nuclei suggests the appearance of higher-order deformations~\cite{Ring2024_PhysRevLett.133.022501}, leading to $d > 3$ which will be more challenging for a systematic study under the PAV approach.

With the VAP extension of the DNO-SM, a detailed spectroscopy comparison between the shell model and the experimental data in the Nobelium region~\cite{Dao2025ischia,Dao2026No254} has been achieved for the first time. The excellent agreement in various even-even, odd-even and odd-odd systems is striking. Notably in the $^{254}$No nucleus, in Fig.~\ref{254No} there is a one-to-one correspondence between theory and experiment~\cite{Dao2026No254}: the rotational band, the isomeric states $8^-(K=8)$, $3^+(K=3)$ and associated $K$-bands which have been the subject of intensive experimental investigations, and also the recently observed Gallagher-Moszkowski structure $4^+,5^+(K=4)$ of the short-lived $3^+(K=3)$ isomer together with a possible low-lying second $0^+$ state. This successful description not only sets a new frontier for the shell model as an unified view of nuclear structure far from stability but also serve as a plain indication of an emergent simplicity resulting from the complex interactions between nucleons at low energy when approaching the limit of nuclear masses.

\begin{figure}[htbp]
  \centering
  \includegraphics[scale=0.35]{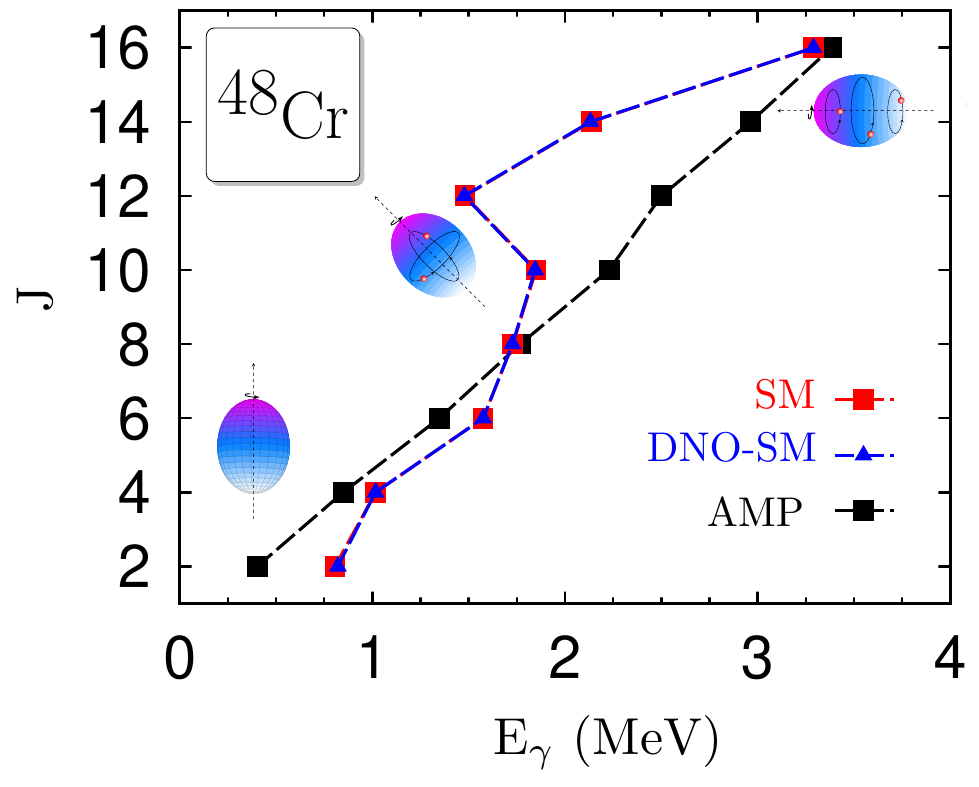}
  \includegraphics[scale=0.40]{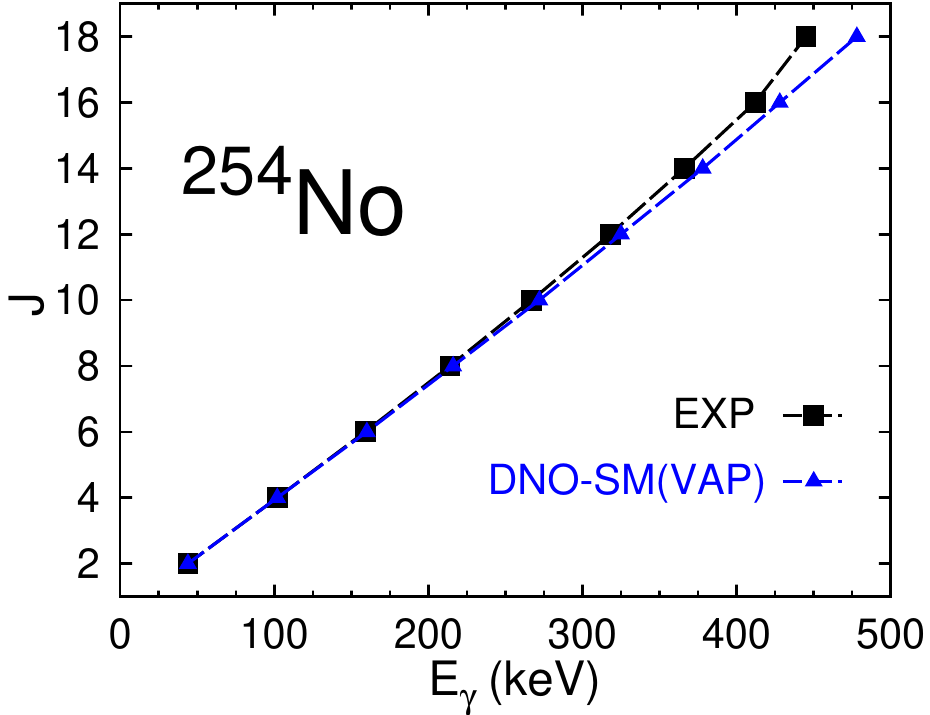}
  \caption{Comparison of the rotational patterns between $^{48}$Cr and $^{254}$No systems. The left panel, reproduced from Ref.~\cite{DNO2026vapSlater}, displays the angular momentum projection, DNO-SM, and full configuration-interaction calculations for $^{48}$Cr using the KB3 interaction. The right panel, reproduced from Ref.~\cite{Dao2025ischia}, displays the DNO-SM calculation compared with experimental benchmarks for $^{254}$No.\label{rotband}}
\end{figure}

Microscopically, deformed heavy nuclei in the vicinity of $^{254}$No exhibit stablized, localized intrinsic deformations where the configuration mixing is highly constrained relative to lighter structural regimes such as $^{86}$Mo. This structural feature is indeed manifest at the single-configuration PHF level when compared with the ground-state rotational band structure revealed by empirical data~\cite{Dao2025ischia}, providing a microscopic rationale for the historical efficacy of the macroscopic Bohr-Mottelson rigid rotor model in the transactinide region~\cite{Reiter1999_PhysRevLett.82.509,Greenlees2012_PhysRevLett.109.012501,Seweryniak2023_PhysRevC.107.L061302}. To see how such a macroscopic image emerges from a microscopic shell-model picture in these superheavy systems is thus reassuring. The alignment of experimental trends with rigid rotational patterns also indicates that pairing correlations, which drive the complex quantum fragmentation observed in light systems, merely act as a perturbative modification in this heavy mass region. This behavior is explicitly highlighted by the comparative analysis of the rotational spectrum of $^{254}$No versus the lighter $^{48}$Cr nucleus in Fig.~\ref{rotband}. 
From a many-body perspective, the  perturbative impact of pairing correlations in the superheavy regime confirms macroscopic collectivity originating from a stable intrinsic structure  well represented by mean-field concepts. The simultaneous manifestation of both macroscopic collective patterns and explicit microscopic features in these superheavy nuclei constitutes a unique structural profile in the nuclear chart. For instance, this coexistence is exclusively pronounced in odd-mass systems such as $^{253}$No and $^{254,255}$Es~\cite{Dao2026No254}, where the impact of correlations beyond the Hartree-Fock mean field mediated through the K-admixture inside the wave function substantially modifies the evaluated magnetic dipole and spectroscopic quadrupole moments, driving the microscopic shell-model solutions toward the empirical data. 

 The systematic description of $^{254}$No validates the capability of the shell model as a unified microscopic approach while simultaneously reinforcing a core principle of the Strasbourg-Madrid collaboration, which could be characterized as a folklore theorem~\cite{RevModPhys.77.427,Nowacki2021_PPNP}: \textit{``There exists an effective two-body interaction that reproduces the experimental data following the monopole way''}. Whether it is possible to deduce the explicit derivation of such monopole-stabilized effective interactions directly from modern inter-nucleon chiral forces remains an open challenge for contemporary \textit{ab-initio} theories.

\section{The
     weak entanglement approximation}

\label{sec:wea}

The final approach we discuss slices the many-body problem in a very different way 
from the first two.  All or nearly all shell-model codes partition the fundamental basis into proton and neutron components,
\begin{equation}
    | \Psi \rangle = \sum_{i,\alpha} c_{i,\alpha} | \psi^p_i \rangle \otimes | \psi^n_\alpha \rangle, \label{PN_partition}
\end{equation}
where $\psi^p_i, \psi^n_\alpha$ are proton and neutron basis wave functions, respectively, and $\otimes$ signifies a tensor product.
Due to conservation of quantum numbers, this makes for a very convenient basis in standard shell-model diagonalization.

Eq.~(\ref{PN_partition}) naturally calls to mind the long-existing but recently fashionable idea of quantum entanglement. The entanglement between any two partitions is straightforward to compute. One carries out a 
singular-value decomposition (also called a Schmidt decomposition) on the amplitudes 
$c_{i,\alpha}$; the easiest way to do this is to construct the \textit{reduced density matrix}
\begin{equation}
    \rho^\mathrm{red}_{i,j} = \sum_\alpha c^*_{i,\alpha} c_{j,\alpha}.
\end{equation}
The normalization of the original wave function leads to the reduced density matrix having a 
trace of one. Now one finds the eigenvalues of the reduced density matrix, which must be real and non-negative. If the eigenvalues $\{ \lambda_a \}$ are $1,0,0, \ldots$, the wave function is unentangled, 
which means the wave function is separable: $| \Psi \rangle = | \Psi^p \rangle \otimes | \Psi^n \rangle$, with only one term.
Otherwise, the wave function is entangled. 

\begin{figure}[htbp]
    \centering
    \includegraphics[width=0.8\linewidth]{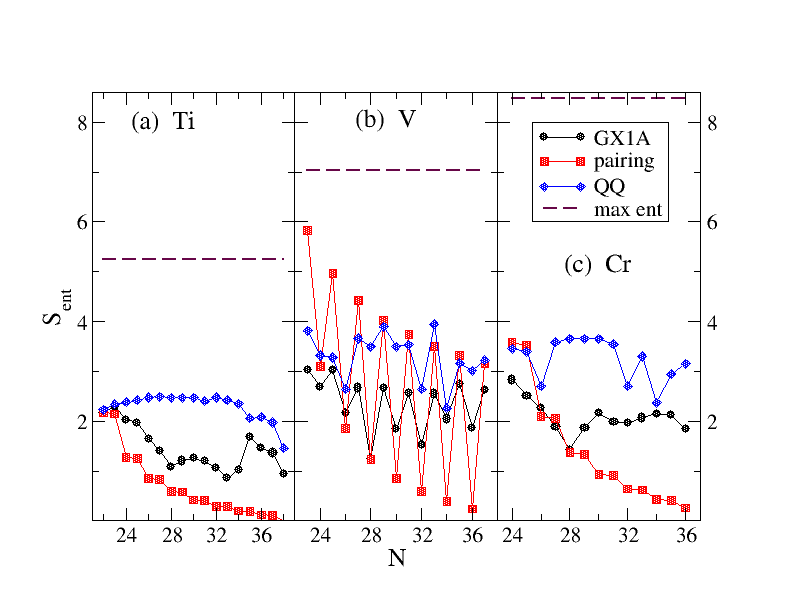}
    \caption{Proton-neutron 
    entanglement entropies for 
    select $pf$-shell nuclides, 
    as a function of neutron number $N$:
    (a) Ti; (b) V; (c) Cr. 
    Here the dashed straight line 
    is the maximum possible entropy,
and (black) circles entropies from 
wave functions generated with the 
realistic GXPF1A interaction, 
(red) squares with isovector pairing, 
and (blue) diamonds with the quadrupole-quadrupole force.
    }
    \label{fig:entropy}
\end{figure}

The eigenvalue spectrum of the reduced density matrix is frequently characterized by 
the entanglement entropy:
\begin{equation}
    S = - \sum_a \lambda_a \ln \lambda_a,
\end{equation}
which is zero for unentangled systems. Because shell-model bases often are partitioned 
 as in Eq.~(\ref{PN_partition}), it is natural and relatively 
easy to compute the entropy of entanglement between proton and neutron partitions~\cite{johnson2023proton}. Empirically, among many different partition scheme, 
proton-neutron partitioning leads to the lowest entanglement entropy~\cite{perez2023quantum} for the ground state and other states low 
in the energy spectrum.

Here we present some example calculations of the proton-neutron 
entanglement entropy. 
Fig.~\ref{fig:entropy} shows
the proton-neutron entanglement 
entropy for three chains of  nuclides in the 
$pf$ valence space, above a 
frozen $^{40}$Ca core: titanium isotopes 
in Fig.~\ref{fig:entropy}(a), 
vanadium isotopes in Fig.~\ref{fig:entropy}(b), and chromium isotopes in Fig.~\ref{fig:entropy}(c). We show the ground state entanglement entropy for three 
shell-model interactions: the 
realistic GXPF1A interaction~\cite{honma2002effective} given by (black) circles, 
the isovector pairing interaction 
given by (red) squares,
and the isoscalar quadrupole-quadrupole interaction given by 
(blue) diamonds. Also shown  in each case  by dashed lines is  
the maximum entropy, defined by 
 $\ln \min (D_p, D_n)$, where $D_p, D_n$ are the 
dimension of the proton and neutron 
component spaces, respectively, a 
result that falls out of the singular value decomposition theorem.

Overall, Fig.~\ref{fig:entropy} shows several important trends. 
The entropy for ground state wave functions generated 
using isovector pairing falls off 
with increasing isospin. 
On top of this decreasing secular behavior, the vanadium isotopes 
show a very pronounced odd-even effect, with the odd-odd isotopes having a much higher entropy than the odd-$A$ isotopes. This is easily understood, as the obligatory coupling 
of the residual odd proton with the 
residual odd neutron increases the entanglement.
(Conversely, isoscalar pairing, 
where pairing of protons with neutrons is mandatory, leads to 
almost maximal entropy~\cite{johnson2023proton}.)
For titanium and chromium isotopes, 
 the entropy 
for even $N$ and odd $N+1$,  
is nearly identical, suggesting the odd neutron is a spectator with minimal contribution  to the entanglement.

Entropies from the isoscalar quadrupole-quadrupole interaction do not display such  strong secular trends with 
isospin. The origin of the fluctuations in the vanadium and chromium isotopic chains is not clear; although not shown, 
in $N=Z$ nuclides, quadrupole-quadrupole exhibits an odd-even 
fluctuation~\cite{johnson2023proton}.

Finally, the realistic case of 
the GXPF1A interaction is, unsurprisingly, somewhere between 
pairing and quadrupole-quadrupole. 
The vanadium chain shows the by-now expected odd-even effect. Both titanium and chromium show dips in the entanglement at the semi-magic shell closure at $N=28$ (and chromium has an additional dip 
at $N=33$, near but not at 
the the filled $N=32$ shell); 
an exactly filled neutron shell would lead to zero entanglement.
(The role of shell structure has 
been discussed elsewhere:
increasing single-particle energies 
reduces the entanglement, by making the full space energetically costly, 
 with the entanglement going to zero at filled shell closures, while 
removing single-particle energies 
and the monopole terms which contribute to shell shell structure increases the entanglement~\cite{johnson2023proton}.)
Overall, there is a trend towards  
 entanglement decreasing with isospin, as previously 
reported~\cite{johnson2023proton},
though
$sd$-shell nuclides display smoother trends~\cite{johnson2025weak} than in the $pf$-shell examples here.

\begin{figure}[htb]
    \centering
    \includegraphics[width=0.8\linewidth]{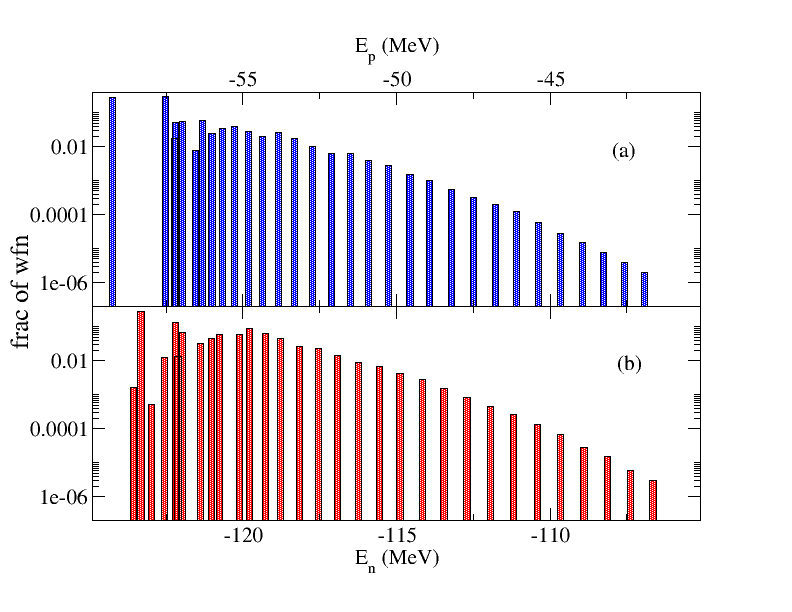}
    \caption{Decomposition of ground state of $^{77}$Se 
    in the $1p$-$0f_{5/2}$-$0g_{9/2}$ space 
    with the realistic interaction JUN45. 
    Panel (a): fraction of wave function 
    in proton eigenstates, as a 
    function of the many-proton eigenenergy; (b) in neutron eigenstates, as function of 
    the many-neutron eigenenergy.
    }
    \label{fig:decomp}
\end{figure}

While some patterns, such as odd-even staggering, can be understood, 
the general trend of low entanglement entropy is not 
simple to explain, though shell structure plays a role~\cite{johnson2023proton}.
The further fact that the entanglement tends to decrease as one goes away 
from $N=Z$ is also not explained, but as evident in Fig.~\ref{fig:entropy}, may be related to pairing. Whatever the 
origin, this isospin effect suggests entanglement may get weaker for 
heavier nuclides, exactly the region which dimensionality tends to 
overwhelm the configuration-interaction shell model.

One can dissect the low entropy further. Fig.~\ref{fig:decomp}, 
decomposes the ground state full-configuration 
shell-model wave function of 
$^{77}$Se, computed using the 
JUN45 interaction~\cite{jun45} in 
the $1p_{1/2,3/2}$-$0f_{5/2}$-$0g_{9/2}$ space above a fixed 
$^{56}$Ni core. One can segregate 
a nuclear Hamiltonian into its 
component parts, $\hat{H}=
\hat{H}_p + \hat{H}_n + \hat{H}_{pn}$,
where $\hat{H}_p$ is the one+two-body Hamiltonian acting only on protons, 
$\hat{H}_n$ acts only on neutrons, 
and $\hat{H}_{pn}$ is the two-body interaction between protons and neutrons. While the full wave function is found by solving $\hat{H}| \Psi \rangle = E | \Psi \rangle$, one can 
also solve $\hat{H}_p | \phi_p\rangle 
= E^i_p | \phi^i_p \rangle$ to obtain the many-proton eigenstates, and similarly 
for neutrons. The Lanczos algorithm~\cite{PhysRevC.91.034313} efficiently finds the 
fraction of the full wave function 
that overlaps a given many-proton 
eigenstates, that is, the fraction 
$| \langle \Psi | \phi_p^i \rangle|^2$, 
at energy $E_p^i$. In Fig.~\ref{fig:decomp}(a) we decompose the ground state into the proton components, and in (b) the neutron components. Although there is some structure at the lowest component energies, in both cases 
the fractions fall off exponentially with component energy. This means that 
one knows in advance the most important contributions to the wave function, and suggests one may not 
need to iteratively refine the 
components. This differs from 
earlier, similar approaches inspired by the density-matrix 
renormalization group formalism that optimized the components through iteration~\cite{papenbrock2005density}.

Here is how the weak entanglement approximation works in practice. One starts by segregating the Hamiltonian $\hat{H}$ into a protons-only Hamiltonian $\hat{H}_p$, a neutrons-only Hamiltonian $\hat{H}_n$, and the proton-neutron Hamiltonian $\hat{H}_{pn}$:
\begin{equation}
    \hat{H} = \hat{H}_p + \hat{H}_n + \hat{H}_{pn}.  
\end{equation}
One constructs the proton basis components by finding low-lying eigenpairs of the proton Hamiltonian working in the proton partition,
\begin{equation}
    \hat{H}_p | \psi^p_i \rangle = E^p_i | \psi^p_i \rangle, \label{p_basis}
\end{equation}
and similarly in the neutron partition,
\begin{equation}
    \hat{H}_n | \psi^n_\alpha \rangle = E^n_\alpha | \psi^n_\alpha \rangle. \label{n_basis}
\end{equation}
This can be done in an $M$-scheme basis with fixed $J_z$,  for example 
with  \texttt{BIGSTICK} or other similar code, but the final eigenpairs in each partition will 
have good angular momentum and parity. Then one can implicitly construct $J$-scheme proton-neutron basis states:
\begin{equation}
    | i, \alpha; J \rangle = \left [ | \psi^p_i, J^p_i \rangle \otimes | \psi^n_\alpha, J^n_\alpha \rangle \right ]_J, \label{pn_basis}
\end{equation}
where the brackets $ [ \ldots ]_J$ indicate coupling  $J_p,J_n$ to total 
angular momentum $J$~\cite{edmonds1996angular}.

At this point it's important to understand several things. First and most important is that 
one only needs an implicit construction of the basis states in Eq.~(\ref{pn_basis}). One can construct the required full Hamiltonian matrix elements from  existing pieces:
\begin{eqnarray}
    \langle i, \alpha; J | \hat{H} | i^\prime, \alpha^\prime; J \rangle 
    = \delta_{J^p_i, J^p_{i^\prime}} \delta_{J^n_\alpha, J^n_{\alpha^\prime}} 
    \left (  \delta_{\alpha \alpha^\prime} \langle \psi^p_i | \hat{H}_p | \psi^p_{i^\prime} \rangle  
    +  \delta_{i i^\prime} \langle \psi^n_\alpha | \hat{H}_n | \psi^n_{\alpha^\prime} \rangle  \right )
    + \langle i, \alpha; J | \hat{H}_{pn} | i^\prime, \alpha^\prime; J \rangle.
\end{eqnarray}
This expression can be simplified. If one uses Eq.~(\ref{p_basis})-(\ref{n_basis}) to construct 
the proton and neutron components, then $\langle \psi^p_i | \hat{H}_p | \psi^p_{i^\prime} \rangle =
\delta_{i i^\prime}E^p_i$, and similarly $\langle \psi^n_\alpha | \hat{H}_n | \psi^n_{\alpha^\prime} \rangle =
 \delta_{\alpha \alpha^\prime} E^n_\alpha$. (The more general matrix element is useful if one wants to 
 calculated expectation values of scalar one- plus two-body operators, such as the radius; it could 
 also be useful in more general constructions of the basis, which has not yet been deeply explored.) 
 Furthermore, the matrix element of the proton-neutron Hamiltonian can be constructed using a 
 Pandya transformation of the proton-neutron matrix elements and using
  the one-body density matrices of the proton components, e.g., 
  $ \langle \psi^p_i | [\hat{c}^\dagger_a \otimes \tilde{c}_b ]_K | \psi^p_{i^\prime} \rangle $, 
  and similarly for neutron one-body densities; see \cite{PhysRevC.110.034305} for details. Here $\hat{c}^\dagger_a$ is the fermion 
  creation operator for the $a$th orbital, and $\tilde{c}$ denotes the time-reversed 
  annihilation operator~\cite{edmonds1996angular}.

Second, if one were to include all 
many-proton levels and all many-neutron levels, one would regain the original full configuration-interaction space. Indeed, this is how the code {\sc NuShellX} operates~\cite{brown2014shell}. 
Instead, the weak entanglement approximation truncates based upon the energies of the 
proton and neutron components.

Overall, the weak entanglement approximation borrows but also simplifies ideas from both density matrix renormalization group and energy-based importance truncation schemes. 
By making a one-step process, that is, by avoiding refinement and iterations, the weak entanglement approximation becomes relatively practical to carry out. 


\subsection{Example}

\begin{figure}[htb]
    \centering
    \includegraphics[width=0.8\linewidth]{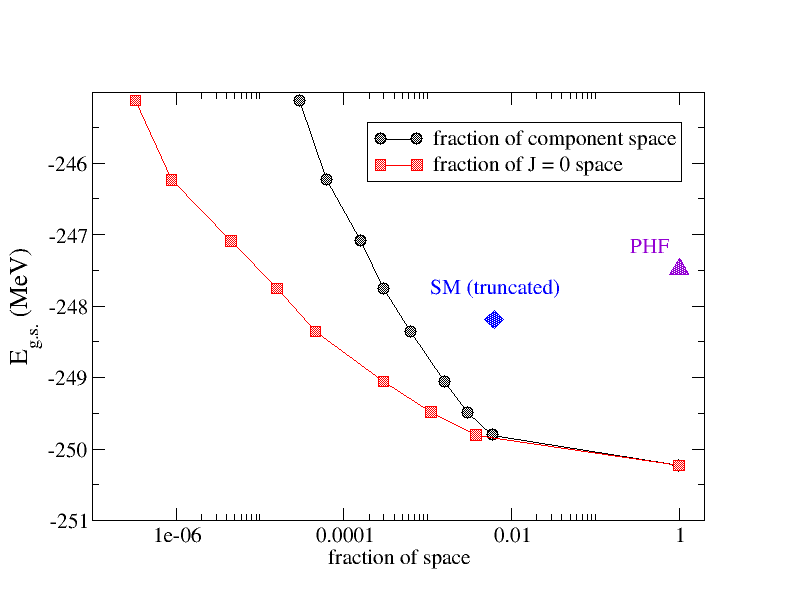}
    \caption{Convergence 
    of the ground state energy 
    of $^{76}$Kr in the $1p$-$0f_{5/2}$-$0g_{9/2}$ space 
    with the realistic interaction JUN45, both as a function 
    of the fraction of the 
    many-proton component space, 
    (black) circles, and 
    of the total $J^\pi=0^+$ space, 
    (red) squares.
 For comparison, we show the 
 ground state energy computed 
in the angular-momentum projected 
Hartree-Fock (PHF) approximation, 
(purple) triangle, and a truncated 
shell model (SM) calculation, 
allowing at most four nucleon 
excited into the $0g_{9/2}$ orbital 
out of the $1p_{1/2,3/2}$ and $0f_{5/2}$ orbitals.
    }
    \label{fig:kr76gsconverge}
\end{figure}

\begin{figure}[htb]
    \centering
    \includegraphics[width=0.8\linewidth]{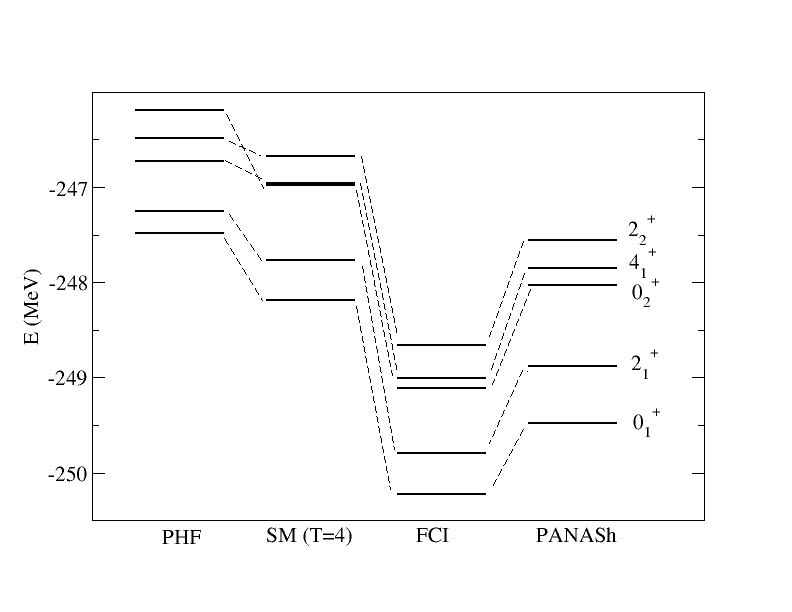}
    \caption{Low-lying spectrum of  $^{76}$Kr 
calculated using angular-momentum
projected Hartree-Fock (PHF), 
a truncated shell-model (SM) calculation 
allowing no more than four nucleons 
excited into the $0g_{9/2}$ orbital 
out of the $1p_{1/2,3/2}$ and $0f_{5/2}$ orbitals, with an $M$-scheme dimension of 53 million;
the full configuration-interaction 
(FCI) calculation with an $M$-scheme dimension of 367 million; and 
the PANASh calculation using 
1000 proton components and 1000 neutron components for the wave function.
    }
    \label{fig:kr76spectrum}
\end{figure}

An example 
calculation  is $^{76}$Kr 
in the $1p_{1/2,3/2}$-$0f_{5/2}$-$0g_{9/2}$ space above a fixed 
$^{56}$Ni core, using the JUN45 
interaction~\cite{jun45}. The full configuration-interaction (FCI) 
$M=0$ basis dimension is about 5.6 billion.
Fig.~\ref{fig:kr76gsconverge} displays 
the convergence of the $J^\pi=0^+$ ground state. 
The model space size is measured two different ways: 
first is the fraction of the (proton) component space 
(dimension 319,000; the dimension of neutron component space is 
about twice this); and the fraction of the $J=0$ space (the FCI $J=0$ 
space has dimension 49 million. Using less than one percent of the 
model space gets  within a few hundred keV of the FCI ground state 
energy.   We also 
compare against a more traditional shell-model truncation, labeled ``SM,'' 
where we allow at most four nucleons excited out of $1p_{1/2}$, $1p_{3/2}$, and $0f_{5/2}$ orbitals into the $0g_{9/2}$ orbital, as well as a PHF calculation as done in Ref.~\cite{Lauber2021}

Fig.~\ref{fig:kr76spectrum} displays the low-lying spectrum, comparing the full-space spectrum (FCI), the PANASh calculation using 1000 proton components and 1000 neutron components, a truncated traditional shell-model calculation (SM $T=4$) allowing up to four nucleons excited 
out of the $1p_{1/2,3/2}$ and $0f_{5/2}$ orbitals ($M$-scheme dimension of 367 million), and the PHF calculation. A particularly telling feature is the excitation energy of the $2_1^+$ state, which is too small for PHF and slightly too large for PANASh. Although  not shown, 
in calculations in the valence space defined by magic numbers 50 and 82, the 
PANASh excitation energy of the $2^+_1$ state is also too large~\cite{PhysRevC.110.034305,johnson2025weak,johnson2025weakrecent}. Conversely, 
PHF habitually gives the $2_1^+$ excitation energy in these regions too small. Given the  study 
in Fig.~\ref{fig:entropy} that suggests pairing ``disentangles'' quickly, but quadrupole-quadrupole does not, one can speculate that PANASh is successfully capturing the mostly like-particle pairing correlations, but not fully correlations from deformation. Under the current methodology, this makes sense: the proton components are generated without the influence of any deformed mean-field generated by the neutrons, and vice versa.  One possible solution would be to modify PANASh by adding external potentials, such as monopole fields as well as deformed quadrupole potentials. Work on this is ongoing.

\subsection{Applying to other many-body methods}

In its initial incarnation, the neutron and proton 
components that go into the PANASh methodology are generated 
by the {\sc Bigstick} $M$-scheme configuration-interaction code. However, as the output components are orthonormal and one 
only needs the diagonal energies and the one-body densities, 
one could just as well generate those components through 
some other method. For example, one could apply this to 
generator-coordinate method calculations, as illustrated~\cite{johnson2025weakrecent} with
$^{60}$Zn in the $pf$ shell using the GX1A interaction. 
The experimental and FCI spectrum show clear signs of 
being vibrational, but the PHF spectrum~\cite{Lauber2021} in this space 
looks, unsurprisingly, rotational; the PHF ground state is 
about 2.5 MeV above the FCI ground state. By carrying out 
constrained Hartree-Fock calculations, one can sample 
different deformations. In that sample calculation, not shown 
here due to space considerations, adding six additional 
reference states improves the quality of the excitation 
spectrum, but only lowers the ground state energy by a fraction 
of an MeV. Segregating the proton and neutron reference states, 
and separately projecting and diagonalizing the proton and neutron components, then combining the components via PANASh, significantly lowers the grounds state energy and 
improves the excitation spectrum~\cite{johnson2025weakrecent}.

In principle, one could easily apply PANASh to a large 
number of many-body methods, such as the MCSM and 
DNO-SM described above, accelerating their convergence.

\subsection{Future developments}

The weak entanglement approximation, and its implementation via PANASh, is still 
in its early days. A number of future developments are planned:

\begin{itemize}
    \item Extension to no-core shell model calculations.

    \item Improve the basis, using external monopole and quadrupole (and possible other) fields when generating the basis; much of the framework for carrying this out has already been built.

\item Extrapolation and uncertainty quantification of results.

    \item Apply to decays and reactions, which initially drove this work. We can already compute density matrices for electromagnetic and weak transitions and spectroscopic factors, but preliminary and unpublished results suggest an improved basis would benefit these important applications. 
    
\end{itemize}

The weak entanglment approximation, motivated by ideas from quantum information theory and driven by careful dissection of nuclear wave functions as expressed above, is a novel and potentially powerful approach to extend the region of applicability of the nuclear configuration-interaction shell model.

\section{Summary}

Shell-model configuration-interaction calculations, which is more or less expansion in a basis, is a powerful approach for nuclear structure.  
As nuclei exhibit a wide array of 
collective behaviors, a key question is how to effectively reproduce collectivity: either through many simple basis states, as done by the widely used and open-source $M$-scheme codes \textsc{Antoine}, \textsc{KShell}, and \textsc{Bigstick}; or to build collectivity directly into the basis states, after the fashion of generator-coordinate approaches. Given that $M$-scheme codes currently top out in 
dimensions of order $10^{10-11}$, 
we have discussed here three paths 
to collective basis states.

The first path is a novel extension of the Monte Carlo Shell Model. The Monte Carlo Shell Model draws basis states from stochastic sampling of the space of Slater determinants, with a variational improvement of selected states; the stochastic search is weighted by a path-integral formalism. More recently, 
the quasi-particle vacua shell model (QVSM) was introduced, 
generalizing the original MCSM formalism to number-projected (and angular-momentum-projected) Bogoliubov vacua. 

The second path, the Discrete Non-Orthogonal Shell Model, shares some conceptual overlap with the first. The DNO-SM also uses a basis of angular-momentum projected Slater determinants, found through a deterministic variation-after-projection search. 
Furthermore, rather than using Bogoliubov vacua, 
the DNO-SM builds in 
the important pairing correlations though time-reversed pairs of particle-hole excitations built on top of deformed Slater determinants.

The final path discussed, the weak entanglement approximation, is quite different:
motivated by the empirical observation that the entanglement between proton and neutron partitions of low-lying wave functions is quite small, one 
builds proton and neutron wave functions independently as eigenstates of the proton-only and neutron-only Hamiltonians, respectively, and then couples them together through the proton-neutron Hamiltonian. 
Here the pairing interaction is well reproduced as pairing is primarily expressed through proton-proton pairs and neutron-neutron pairs. Deformation, on the other hand, is driven largely by the proton-neutron quadrupole-quadrupole interaction.

There are other possible approaches, not all of which we can discuss in detail or even mention here. 
Symmetry-adapted frameworks~\cite{dytrych2008ab,mccoy2026symplectic} have both the attraction and the challenges of group theory. 
We have only alluded to the important topic of the valence space in-medium similarity renormalization group~\cite{PhysRevLett.113.142501}, which brings \textit{ab initio} rigor to creating valence space interactions and have been key to extending the reach of the shell model.
Recent papers have revived  a popular idea, of stochastically selecting $M$-scheme basis states~\cite{hu2026fulla,hu2026fullb}.

Going beyond configuration-interaction methods, we have not broached other important many-body methods for nuclear structure, such as coupled-clusters~\cite{hagen2014coupled} and additional quantum Monte Carlo methods such as Green's Function Monte Carlo~\cite{PhysRevC.36.2026,lynn2019quantum}. 
Finally, a tempting approach in the new era of quantum information theory is tensor networks, often under the old name of density matrix renormalization group~\cite{tichai2023combining}. Not all of these approaches will be practical or widely adopted, but the field of modeling nuclear structure suggests a rich and inviting future.

\section*{Acknowlegements} 
This material is based upon work (C.W.J.) supported by the U.S. Department of Energy, Office of Science, Office of Nuclear Physics, 
under Award Number  DE-FG02-03ER41272.
N.S. acknowledges Takashi Abe, Anil Kumar, Takahiro Mizusaki, Takaharu Otsuka, Yusuke Tsunoda, Yutaka Utsuno, and Kota Yanase for a long standing collaboration about the MCSM, and the financial support of the KAKENHI budgets (25K00995, 25H01268). D.D.D. and F.N. acknowledge the financial support from CNRS/IN2P3, France, via ABI-CONFI and  ABI-CONFI-II Master projects. 

\bibliographystyle{unsrt}
\bibliography{shellmodel}

\end{document}